\documentclass[aps,pra,10pt,twocolumn,superscriptaddress,amsmath,amssymb,
               nofootinbib,longbibliography]{revtex4-2}
\usepackage{graphicx,mathtools,bm}
\usepackage{color}
\definecolor{linkblue}{RGB}{0,59,148}
\usepackage[colorlinks=true,allcolors=linkblue,bookmarksnumbered=true]{hyperref}
\hypersetup{
  pdftitle={Exact realization of quantum natural gradient descent by directly measuring the quantum Fisher information matrix},
  pdfauthor={Qian Xie, Ben Wang, Qianyi Wang, and Lijian Zhang},
  pdfsubject={Phys. Rev. A 114, 062625 (2026). Published 29 December 2026. DOI 10.1103/1lbz-chl9}
}
\newcommand{\ket}[1]{\lvert #1\rangle}
\newcommand{\nju}{National Laboratory of Solid State Microstructures, Key
Laboratory of Intelligent Optical Sensing and Manipulation, College of
Engineering and Applied Sciences, and Collaborative Innovation Center of
Advanced Microstructures, Nanjing University, Nanjing, Jiangsu 210093, China}

\begin{document}

\title{Exact realization of quantum natural gradient descent by directly
measuring the quantum Fisher information matrix}

\author{\href{https://orcid.org/0009-0001-6133-558X}{\textcolor{black}{Qian Xie}}}
\affiliation{\nju}
\author{\href{https://orcid.org/0009-0001-0484-4572}{\textcolor{black}{Ben Wang}}}
\email[Contact author: ]{ben.wang@cumt.edu.cn}
\affiliation{\nju}
\affiliation{School of Materials Science and Physics, China University of
Mining and Technology, Xuzhou, Jiangsu 221116, China}
\author{\href{https://orcid.org/0000-0002-7264-9410}{\textcolor{black}{Qianyi Wang}}}
\affiliation{\nju}
\author{\href{https://orcid.org/0000-0002-3247-9189}{\textcolor{black}{Lijian Zhang}}}
\email[Contact author: ]{lijian.zhang@nju.edu.cn}
\affiliation{\nju}
\makeatletter
\renewcommand{\frontmatter@RRAP@format}{\small\centering}
\makeatother
\date[]{(Received 4 May 2026, accepted 1 December 2026, published 29 December 2026)\\[2pt]
  \href{https://doi.org/10.1103/1lbz-chl9}{Phys. Rev. A \textbf{114}, 062625 (2026)}\quad
  DOI: \href{https://doi.org/10.1103/1lbz-chl9}{10.1103/1lbz-chl9}\quad
  \textcopyright{} 2026 American Physical Society}

\begin{abstract}
Variational quantum algorithms are promising candidates for noisy
intermediate-scale quantum devices. They combine parametrized quantum circuits
with classical optimization routines, thereby reducing circuit-depth
requirements while retaining quantum-state expressibility. A suitable choice of
parametrized quantum circuits and optimization algorithms can significantly
accelerate the convergence rate of the cost function. Different parametrization
strategies will result in various parameter space geometric structures reflected
by the quantum Fisher information (QFI) matrix in the quantum scenario.
Meanwhile, employing parameter-shift rules (PSRs) to measure the QFI matrix has
been proposed to enhance measurement accuracy, yet it has not been
experimentally demonstrated. In this work we develop a PSR-based framework for
QFI matrix estimation under a specific parametrized ansatz of
arbitrary-dimensional pure states. As a demonstration, we experimentally measure
the QFI matrix of a qubit state and use the measured matrix to implement the
quantum natural gradient descent (QNGD) algorithm in a closed optimization loop.
In the qubit experiment, QNGD reaches the
same target fidelity as vanilla gradient descent
with fewer optimization iterations and less cumulative
integration time. Finite-shot simulations for higher-dimensional states further
show that the natural gradient methods retain an advantage in iteration count.
This work presents a systematic technique for measuring the QFI matrix and
performing QNGD, thereby facilitating the advancement of rapidly scalable
quantum computation practically.
\end{abstract}
\maketitle

\section{Introduction\label{Introduction}}

Variational quantum algorithms have recently exhibited promising potential in
the noisy intermediate-scale quantum era across various applications, including
quantum machine learning~\cite{Havlicek2019, Mitarai_2018, Schuld_2019_prl}, the
variational quantum eigensolver~\cite{Kandala2017_nature, Peruzzo2014_nc,
Wang_2019_prl}, quantum metrology~\cite{Kaubruegger_2019_prl}, etc. The
appeal of variational quantum algorithms stems from their hybrid
quantum-classical structure, which can run the parametrized quantum circuit
(PQC) on a quantum computer and delegate the parameter optimization to a
classical optimizer, thus enabling a shallower PQC and limiting the total
accumulated system noise~\cite{Cerezo_2021_nrp}.

Generally, addressing an optimization problem efficiently requires the selection
of a suitable gradient descent algorithm for the classical optimizer. An
inappropriate choice can lead to significant expenditure of both quantum and
classical resources. In the variational quantum algorithms scenario, the PQC
maps the flat Euclidean parameter space to the quantum-state space with
Riemannian metric~\cite{Katabarwa_quantum_2022}. The distance between different
states should take the Riemannian metric into account~\cite{James_mlr_2020,
sohail_npj_2025}. Therefore, the evolution of a quantum state on the Riemannian
manifold with parameters updated by vanilla gradient descent (VGD) will not be
along the steepest descent direction. Analogously to the natural gradient
descent~\cite{Amari_1998}, which uses the Fisher information matrix as the
Riemannian metric of the statistical manifold, the quantum natural gradient
descent (QNGD) employs the quantum Fisher information (QFI) matrix as the
Riemannian metric in the quantum setting and thus moves in the steepest descent
direction with respect to the quantum information geometry. While QNGD offers
several advantages over VGD, including a faster convergence rate,
reparametrization invariance~\cite{Stokes_2020_quantum},
noise robustness~\cite{Koczor_2022_pra}, and the ability to avoid local
minima~\cite{Wierichs_2020_prr}, its successful implementation hinges on the
accurate estimation of the QFI matrix. The precise measurement of the QFI matrix
is extremely challenging and costly. Various algorithms utilizing approximated
metrics to accelerate convergence have been proposed~\cite{Sweke2020_quantum,
Kolotouros2024_quantum, harrow_2021_prl}. Recently, several works have measured
QFI with different protocols~\cite{Vitale_2024_PRXQuantum, Yu_2021_prr,
Tan_2019_prl, Yi_2023_prr, Beckey_2022_prr, Rath_2021_prl, liu2024_arxiv,
Zhang_2025_prl, Gacon_2023_ieee, Halla_2025_quantum, Imai_2026_prl}.
However, these studies are constrained by several limitations, including a
restriction to single-parameter QFI estimation, the necessity for complex
measurement schemes, and a susceptibility to imprecise results. Owing to the
hardware friendliness and the ease in measuring higher-order partial
derivatives, parameter-shift rules (PSRs) have been proposed in several works
for accurately measuring the QFI matrix without requiring full-state tomography
of the density matrix~\cite{mari_2021_pra, Meyer2021_quantum,
Haug_PRXQuantum_2021, ho_epj_2023}, yet it has not been experimentally
demonstrated.

In this work we propose a PQC for parametrizing states of arbitrary dimension
and derive the corresponding exact QFI matrix elements via PSRs. Experimental
validation confirms that the PSR-based measurement of the QFI matrix surpasses
the perturbation methods for the qubit case. Furthermore, we experimentally
apply these QFI results to QNGD and achieve a faster convergence rate than VGD.
To assess the higher-dimensional performance of the proposed framework under
finite sampling, we further compare QNGD, its diagonal-metric approximation
(A-QNGD), and VGD for Hilbert-space dimensions \(n=3,6,\) and \(9\), finding that
the natural gradient methods retain an iteration-count advantage while A-QNGD
provides a more favorable measurement-cost trade-off in the higher-dimensional
cases studied.

\begin{figure}[t]
  \centering
  \includegraphics[width=\linewidth]{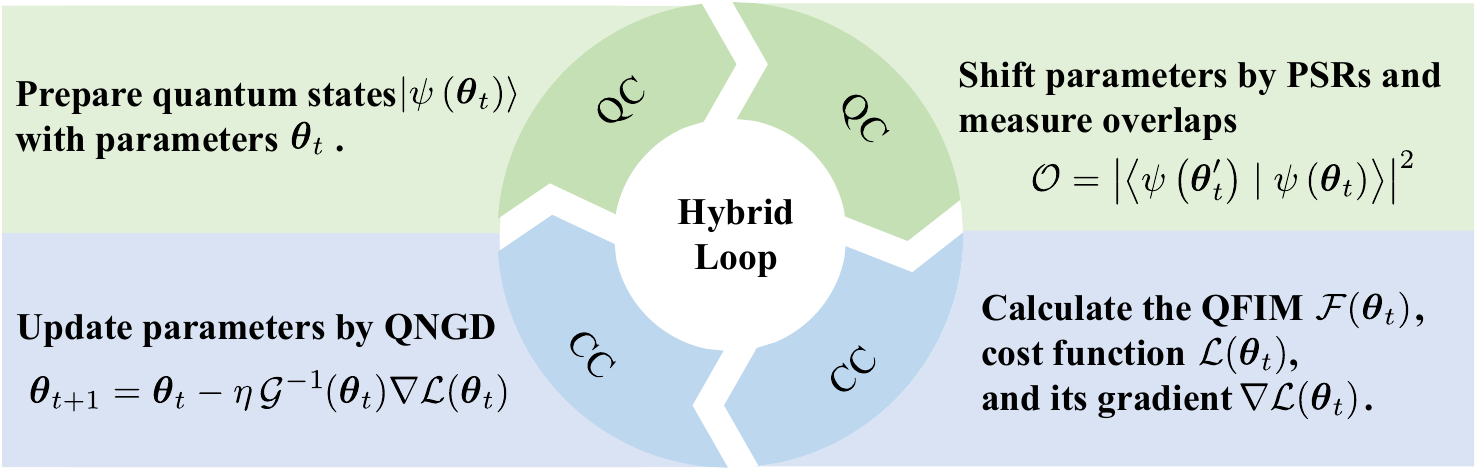}
  \caption{Schematic diagram of the hybrid quantum-classical loop using QNGD as
the parameter update rule. Before the loop starts, the ansatz and initial
parameters should be input into the quantum computer. The quantum computer then
measures the prepared quantum-state overlaps based on the PSRs and sends the
data to the classical computer. According to the acquired data, the classical
computer calculates the QFI matrix, cost function, and its gradient to update
the parameters using the QNGD algorithm. The loop ends when the result meets the
precision requirements and outputs an estimate of the solution to the problem. }
  \label{loop}
\end{figure}

\section{Theory\label{Theory}}
\subsection{Preliminaries of the QFI matrix}
The QFI matrix plays an important role in quantum metrology as it quantifies how
precisely one can estimate the parameters $\boldsymbol{\theta} =
(\theta_1,\ldots,\theta_d)$ encoded in the quantum state
$\rho(\boldsymbol{\theta})$~\cite{Braunstein_1994_prl}. Operationally, it
measures the distinguishability of nearby states and is linked to the
infinitesimal Bures distance via~\cite{Liu_2020}
\begin{equation}
 \mathrm{d}_{\mathrm{B}}^{2}(\rho(\boldsymbol{\theta}),
\rho(\boldsymbol{\theta}+\mathrm{d} \boldsymbol{\theta}))=\frac{1}{4} \sum_{\mu
\nu} \mathcal{F}_{\mu \nu} \mathrm{d} \theta_{\mu} \mathrm{d} \theta_{\nu},
 \label{1}
\end{equation}
where $\mathcal{F}_{\mu\nu}$ is the element of the QFI matrix. Bures distance is
defined by the fidelity~\cite{Nielsen_Chuang_2010} as
$\mathrm{d}_{\mathrm{B}}^{2}\left(\rho,\sigma\right) =
2-2\sqrt{f\left(\rho,\sigma\right)}$, with fidelity $f\left(\rho,
\sigma\right):=\left(\operatorname{Tr} \sqrt{\sqrt{\rho} \sigma
\sqrt{\rho}}\right)^2$ quantifying the similarity of two quantum states $\rho$
and $\sigma$. For two states belonging to the same parametrized family
$\rho(\boldsymbol{\theta})$, we use throughout the shorthand
$f(\boldsymbol{\theta};\boldsymbol{\theta}')
\equiv
f\!\left(
\rho(\boldsymbol{\theta}),
\rho(\boldsymbol{\theta}')
\right)$, where the semicolon separates the parameter sets associated with the
two states. If the parameter $\theta_k$ is perturbed by $\delta$, the QFI matrix
can be written as (see Appendix~\ref{si:A} of the Supplemental Material (SM)~\cite{si})
\begin{equation}
    \begin{aligned}
\mathcal{F}_{\mu\mu}
&=
\lim_{\delta\rightarrow0}
4\frac{
1-f\!\left(
\boldsymbol{\theta};
\boldsymbol{\theta}+\delta\mathbf e_\mu
\right)
}{\delta^2},
\\
\mathcal{F}_{\mu\nu}
&=
\lim_{\delta\rightarrow0}
2\frac{
1-f\!\left(
\boldsymbol{\theta};
\boldsymbol{\theta}
+\delta\mathbf e_\mu
+\delta\mathbf e_\nu
\right)
}{\delta^2}
-\frac{\mathcal{F}_{\mu\mu}+\mathcal{F}_{\nu\nu}}{2},
\label{5}
\end{aligned}
\end{equation}
where $\boldsymbol{e}_k$ is a unit vector in the $k$th element of the
$\boldsymbol{\theta}$ direction. Therefore, the entire QFI matrix can be
estimated by the second-order approximation (SOA) approach. In the absence of
measurement errors, reducing $\delta$
reduces the finite-difference truncation error.
In practice, however, division by $\delta^2$ amplifies errors
in the measured fidelities, creating a trade-off between
truncation error and measurement uncertainty. Alternatively, the QFI matrix can
be obtained from the local Hessian of the fidelity, thereby allowing the QFI
elements to be evaluated exactly by PSRs without the truncation error of the SOA
method.

\subsection{PSR-based QFI matrix estimation for an arbitrary-dimensional
pure-state ansatz}\label{sec:psr-ansatz}

Parameter-shift rules provide an exact way to evaluate derivatives of functions that can be
expressed as finite Fourier series, using only a finite number of function
evaluations at prescribed shifted points~\cite{Wierichs_2022_quantum}. In many
PQCs, the fidelity is a trigonometric function of the circuit parameters, making
PSRs particularly suitable for QFI matrix estimation. A direct application of
PSRs to the Bures distance, however, is complicated by the square root of the
fidelity in its definition.

To avoid this difficulty, we introduce the sine
distance~\cite{Gilchrist_PhysRevA_2005, rastegin_2006, Cerezo_2020_quantum}
$\mathrm{d}_{\mathrm{S}}^{2}(\rho(\boldsymbol{\theta}),
\rho(\boldsymbol{\theta}+ \boldsymbol{\delta})) = 1-f\left(\boldsymbol{\theta};
\boldsymbol{\theta}+ \boldsymbol{\delta}\right)$.
Since the first-order derivatives of the fidelity with respect to $\delta_{\mu}$
and $\delta_{\nu}$ vanish at $\boldsymbol{\delta}=0$, the Bures distance and the
sine distance yield identical Hessians at this point, as proven in Appendix~\ref{si:B} of
SM~\cite{si}. The QFI matrix then follows from the fidelity Hessian as
\begin{equation}
\mathcal{F}_{\mu\nu}
=
-2
\left.
\frac{\partial^2}
{\partial\delta_\mu\partial\delta_\nu}
f\!\left(
\boldsymbol{\theta};
\boldsymbol{\theta}+\boldsymbol{\delta}
\right)
\right|_{\boldsymbol{\delta}=0},
\end{equation}
with $\delta_k$ denoting the perturbation applied to the $k$th component of
$\boldsymbol{\theta}$. This relation allows the QFI matrix to be evaluated
exactly through PSRs.

We now extend the PSR-based QFI matrix measurement to an $n$-dimensional pure
state. The state is parametrized as
$|\psi(\boldsymbol{\theta})\rangle =
c_1|1\rangle+\cdots+c_k|k\rangle+\cdots+c_n|n\rangle$,
with coefficients
$c_1 = \cos(\frac{\theta_1}{2})$,
$c_k = \sin(\frac{\theta_1}{2}) \left[ \prod_{j=2}^{k-1} \sin(\theta_j) \right]
\cos(\theta_k) e^{i\phi_{k-1}}\ (2 \le k \le n-1)$,
and
$c_n = \sin(\frac{\theta_1}{2}) \left[ \prod_{j=2}^{n-1} \sin(\theta_j) \right]
e^{i\phi_{n-1}}$.
Here the empty product is defined as $\prod_{j=a}^{b}\sin(\theta_j)=1$ for
$b<a$.
This parametrization requires $2n-2$ real parameters,
$\boldsymbol{\theta} = (\theta_1,\theta_2,\ldots,\theta_{n-1},\phi_1,\phi_{2},%
\ldots,\phi_{n-1})$,
which is the minimal number needed to characterize a general $n$-dimensional
pure state up to a global phase. Correspondingly, the perturbation vector
follows the same ordering as the parameter vector: $\boldsymbol{\delta}=
(\delta_{\theta_1},\ldots,\delta_{\theta_{n-1}},
\delta_{\phi_1},\ldots,\delta_{\phi_{n-1}})
\equiv
(\delta_{1},\ldots,\delta_{{n-1}},
\delta_{n},\ldots,\delta_{{2n-2}})$. For this parametrization, the fidelity is
$f(\boldsymbol{\theta};
\boldsymbol{\theta}+\boldsymbol{\delta})
=
\left|
\langle\psi(\boldsymbol{\theta}+\boldsymbol{\delta})
|\psi(\boldsymbol{\theta})\rangle
\right|^2$, which can be
expanded as
\begin{widetext}
    \begin{align}
        f(\boldsymbol{\theta};\boldsymbol{\theta}+\boldsymbol{\delta}) &= \left|
\sum_{k=1}^{n} c_k^*(\boldsymbol{\theta} + \boldsymbol{\delta})
c_k(\boldsymbol{\theta}) \right|^2 \nonumber \\
        &=\cos^2\left(\frac{\theta_1}{2}\right)\cos^2\left(\frac{\theta_1+%
\delta_1}{2}\right)+\sin^2\left(\frac{\theta_1}{2}\right)%
\sin^2\left(\frac{\theta_1+\delta_1}{2}\right)\cos^2\left(\theta_2\right)%
\cos^2\left(\theta_2+\delta_2\right) \nonumber \\
        &+2\cos\left(\frac{\theta_1}{2}\right)\sin\left(\frac{\theta_1}{2}%
\right)\cos\left(\frac{\theta_1+\delta_1}{2}\right)\sin\left(\frac{\theta_1+%
\delta_1}{2}\right)\cos\left(\theta_2\right)\cos\left(\theta_2+\delta_2\right)%
\cos(\delta_n)+\cdots\,.
    \end{align}
\end{widetext}
The perturbations are classified according to their
frequency structure into
$\mathcal{S}_1
=
\{\delta_1\}
\cup
\{\delta_j \mid n\leq j\leq 2n-2\}$
and $\mathcal{S}_2=\varnothing$ for $n=2$ and
$\mathcal{S}_2=\{\delta_j \mid 2\leq j\leq n-1\}$ for $n\geq3$. For a perturbation in $\mathcal{S}_1$, the fidelity has
at most one nonzero angular frequency, namely, $1$.
For a perturbation in $\mathcal{S}_2$, the angular
frequencies $1$ and $2$ may both occur. In both cases, the required second-order
partial derivatives can be evaluated directly by PSRs using only a finite number
of fidelity evaluations~\cite{mari_2021_pra, Wierichs_2022_quantum,
Kyriienko_PhysRevA_2021}. For a $(2n-2)\times(2n-2)$ QFI matrix, the number of
independent elements to be evaluated is $2(n-1)^2+n-1$.

The PSR evaluation of $\mathcal{F}_{\mu\nu}$ can be classified into three cases
according to whether the perturbations $\delta_\mu$ and $\delta_\nu$ belong to
$\mathcal{S}_1$ or $\mathcal{S}_2$. In the first case, $\delta_\mu,\delta_\nu\in
\mathcal{S}_1$, and the fidelity is a single-frequency trigonometric function of
either perturbation variable, with angular frequency 1. The corresponding QFI
matrix element is
\begin{equation}
    \mathcal{F}_{\mu\nu} =  -\frac{1}{2} \sum_{\substack{x,y=\pm 1}} x y f\left( \boldsymbol{\theta};\tilde{\boldsymbol{\theta}}_1(x,y) \right),
\end{equation}
with the shifted parameter vector
$\tilde{\boldsymbol{\theta}}_1(x,y) =\boldsymbol{\theta} +  \frac{x}{2}\pi
\mathbf{e}_{\mu} +  \frac{y}{2}\pi \mathbf{e}_{\nu}$.

In the second case, both perturbations belong to $\mathcal{S}_2$. The fidelity
then contains two equidistant frequencies $1$ and $2$. For a general function
with equidistant frequencies
$E\left(t\right)=a_{0}+\sum_{\ell=1}^{R} [a_{\ell} \cos \left(\ell
t\right)+b_{\ell} \sin \left(\ell t\right)]$,
the PSR derivative is given by
\begin{equation}
    E^{\prime}(t)=\sum_{x=1}^{2 R} E\left(t+\frac{2 x-1}{2 R} \pi\right)
\frac{(-1)^{x-1}}{4 R \sin ^{2}\left(\frac{2 x-1}{4 R} \pi\right)}.
\end{equation}
For the present parametrization, $R=2$, leading to
\begingroup
\small
\thinmuskip=2mu \medmuskip=2mu \thickmuskip=3mu
\begin{equation}
    \mathcal{F}_{\mu\nu} =\sum_{x,y=1}^4\frac{(-1)^{x+y-1}}%
{32\sin^2\left(\frac{2x-1}{8}\pi\right)\sin^2\left(\frac{2y-1}{8}\pi\right)}%
f\bigl(\boldsymbol{\theta};\tilde{\boldsymbol{\theta}}_2(x,y)\bigr),
\end{equation}
\endgroup
with
$\tilde{\boldsymbol{\theta}}_2(x,y) =
\boldsymbol{\theta}+\frac{2x-1}{4}\pi\mathbf{e}_{\mu}+\frac{2y-1}{4}%
\pi\mathbf{e}_{\nu}$.

The third case involves one perturbation from $\mathcal{S}_1$ and the other from
$\mathcal{S}_2$. Taking $\delta_\mu\in \mathcal{S}_1$ and $\delta_\nu\in
\mathcal{S}_2$, the mixed-frequency PSR gives
\begin{equation}
        \mathcal{F}_{\mu\nu} = \sum_{x=\pm1}\sum_{y=1}^4\frac{x(-1)^{y}}%
{8\sin^2\left(\frac{2y-1}{8}\pi\right)}f\left(\boldsymbol{\theta}%
;\tilde{\boldsymbol{\theta}}_3(x,y)\right ),
        \label{b6}
\end{equation}
with
$\tilde{\boldsymbol{\theta}}_3(x,y) =
\boldsymbol{\theta}+\frac{x}{2}\pi\mathbf{e}_{\mu}+\frac{2y-1}{4}\pi\mathbf{e}%
_{\nu}$.

Taken together, these three cases provide a finite-evaluation procedure for
determining the full QFI matrix of the arbitrary-dimensional state generated by
the proposed ansatz. The complete results are summarized in Table~\ref{table1}.

\begin{table*}
\caption{Formulas for the QFI matrix elements $\mathcal{F}_{\mu\nu}$ using PSRs
for the $n$-dimensional pure states. The calculations are classified into three
categories based on whether the corresponding parameters $\delta_{\mu}$ and
$\delta_{\nu}$ belong to the single-frequency set $\mathcal{S}_1$ or the
dual-frequency set $\mathcal{S}_2$. For each category, the table lists the number of
independent elements and expresses each QFI matrix element as a linear
combination of fidelity values $f(\boldsymbol{\theta};\boldsymbol{\theta}^\prime)$.}
\begin{ruledtabular}
\begin{tabular}{cccc}
     Category& Conditions &Number of elements & QFI matrix elements
$\mathcal{F}_{\mu\nu}$ \\ \hline
    1 & $\delta_{\mu(\nu)}\in \mathcal{S}_1$ &$\frac{n^2+n}{2}$ & $\displaystyle
-\frac{1}{2} \sum_{\substack{x,y=\pm 1}} x y f\left( \boldsymbol{\theta};
\boldsymbol{\theta} +  \frac{x}{2}\pi \mathbf{e}_{\mu} +  \frac{y}{2}\pi
\mathbf{e}_{\nu}\right)$ \\
    2 & $\delta_{\mu(\nu)}\in \mathcal{S}_2$ & $\frac{n^2-3n+2}{2}$
&$\displaystyle \sum_{x,y=1}^4\frac{(-1)^{x+y-1}}{32\sin^2\left(\frac{2x-1}{8}%
\pi\right)\sin^2\left(\frac{2y-1}{8}\pi\right)}f\left(\boldsymbol{\theta}%
;\boldsymbol{\theta}+\frac{2x-1}{4}\pi\mathbf{e}_{\mu}+\frac{2y-1}{4}%
\pi\mathbf{e}_{\nu}\right)$ \\
    3 & $\delta_{\mu(\nu)}\in \mathcal{S}_{1(2)}$ & $n^2-2n$ &$\displaystyle
\sum_{x=\pm1}\sum_{y=1}^4\frac{x(-1)^{y}}{8\sin^2\left(\frac{2y-1}{8}\pi\right)%
}f\left(\boldsymbol{\theta};\boldsymbol{\theta}+\frac{x}{2}\pi\mathbf{e}_{\mu}+%
\frac{2y-1}{4}\pi\mathbf{e}_{\nu}\right )$\\
\end{tabular}
\end{ruledtabular}
\label{table1}
\end{table*}

\begin{figure*}[!tbp]
  \centering
  \includegraphics[width=\linewidth]{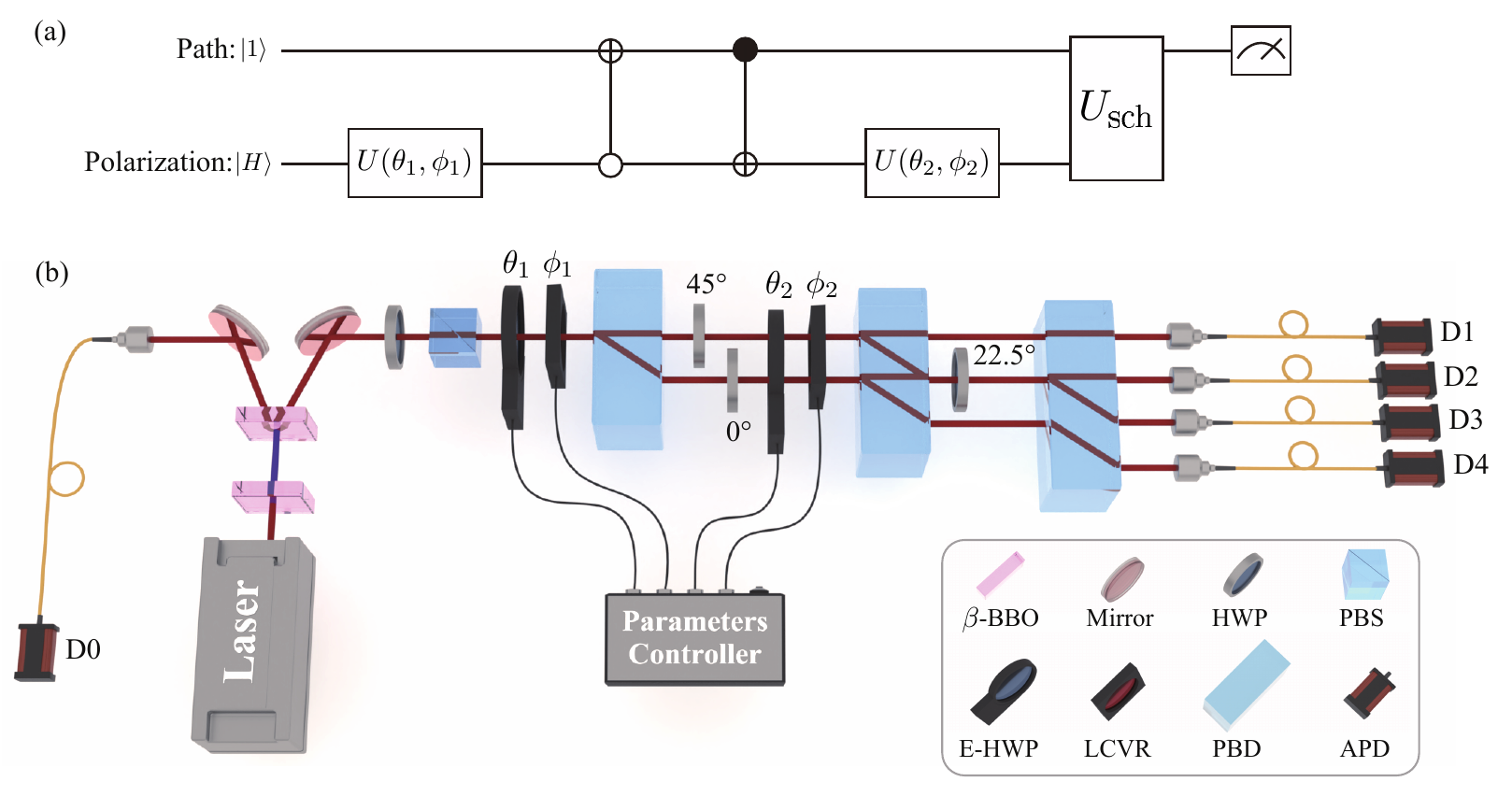}
  \caption{(a) Quantum circuit. (b) Experimental setup. {A mode-locked
Ti:sapphire laser (Mira-HP, Coherent) delivered 150-fs pulses centered at 830 nm
with a repetition rate of 76 MHz. The laser pulses were frequency doubled in a
$\beta$-barium borate ($\beta$-BBO) crystal to generate a second-harmonic beam
at 415 nm. The resulting beam pumped a second $\beta$-BBO crystal, cut and
aligned for type-II beamlike degenerate spontaneous parametric down-conversion, producing signal-idler photon pairs centered at 830 nm.} The path and
polarization degrees of freedom encode the two
input qubits. Two pairs of electronically controlled
half waveplates (E-HWPs) and liquid-crystal variable
retarders (LCVRs) control their parameters.
A collective Schur-basis measurement resolves the four
outcomes at avalanche photodiodes (APDs) D1--D4. Here HWP denotes
half waveplate; PBS,
polarizing beam splitter; PBD, polarizing beam displacer; and FC, fiber coupler.}
  \label{fig:optical_setup}
\end{figure*}
\subsection{QFI matrix estimation for a qubit and application to QNGD}
To demonstrate the feasibility of our proposed scheme, we focus on a qubit
system as an example: $|\psi(\theta,\phi)\rangle =
\cos(2\theta)|H\rangle+\text{e}^{i\phi}\sin(2\theta)|V\rangle$. This
parametrization differs slightly from the one presented in Sec.~\ref{sec:psr-ansatz}. We use $2\theta$ instead of $\frac{\theta}{2}$ as this choice provides
convenience for the subsequent experiments. For the state
$|\psi(\theta,\phi)\rangle$ the QFI matrix can be calculated by the PSRs
\begingroup
\thinmuskip=2mu \medmuskip=2mu \thickmuskip=3mu
\begin{equation}
\begin{aligned}
\mathcal{F}_{\theta \theta} &= 16 \left[ 1 - f \left( \theta, \phi;
\theta + \frac{\pi}{4}, \phi  \right) \right], \\
\mathcal{F}_{\theta \phi} &=\mathcal{F}_{\phi\theta}=-2 \sum_{\substack{x,y=\pm
1}} x y f\left( \theta, \phi; \theta+x\frac{\pi}{8}, \phi+y\frac{\pi}{2}
\right) ,\\
\mathcal{F}_{\phi \phi} &= 1 - f \left( \theta, \phi;\theta , \phi+\pi
\right).
\end{aligned}
\label{7}
\end{equation}
\endgroup

This approach allows the entire QFI matrix of the pure-state
family to be determined without approximation and without full-state tomography. For the phase-damped qubit considered below,
we establish and use an exact PSR relation for the mean-phase
element,
$\mathcal{F}_{\bar{\phi}\bar{\phi}}
=1-f(\theta,\bar{\phi};\theta,\bar{\phi}+\pi)$.
The fidelity under finite shifts of $\theta$ is not globally a
single-frequency function and therefore the pure-state
$\theta$-shift formula is not extended to this mixed-state family.
See Appendix~\ref{si:D} of SM~\cite{si} for details.

Both the SOA and PSRs require the efficient estimation of the fidelity. For pure
states, the fidelity is simplified to the overlap between two states
$f(\psi,\varphi) = \left|\langle\varphi|\psi\rangle\right|^2 $. Meanwhile, for
mixed states, it is difficult to measure fidelity directly. Hence, we introduce
the superfidelity $g(\rho,\sigma) =
\operatorname{Tr}(\rho\sigma)+\sqrt{1-\operatorname{Tr}(\rho^2)}\sqrt{1-%
\operatorname{Tr}(\sigma^2)}$, which is the upper bound of the fidelity
$f(\rho,\sigma)\leq g(\rho,\sigma)$~\cite{Mendon_PhysRevA_2008,cerezo_QSC_2021}.
The equality holds for any two qubit states~\cite{Miszczak_2008}. The
measurability of the overlap $\mathcal{O}$ ensures the ability to determine the
fidelity. To circumvent the need for full-state tomography, a collective
measurement on the product state $\rho\otimes\sigma$ is employed to determine
the overlap $\mathcal{O}(\rho,\sigma) = \operatorname{Tr}(\rho\sigma)$ between
the states $\rho$ and $\sigma$. This approach is equivalent to the {\small SWAP} test and
Hong-Ou-Mandel interference~\cite{Garcia_PhysRevA_2013,
Giovannetti_PhysRevLett_2020, wang_SC_2025, Zhan_2025_light}.

As mentioned before, the QFI matrix contains geometry information about the
quantum-state space. It is useful to solve optimization problems with a faster
convergence rate. While VGD updates the parameters via
$\boldsymbol{\theta}_{t+1} = \boldsymbol{\theta}_t -
\eta\nabla\mathcal{L}(\boldsymbol{\theta}_t) $, where $\eta$ is the step size
and $\mathcal{L}$ is the cost function, this corresponds to steepest descent in
the Euclidean parameter space. On the other hand, QNGD leverages the QFI matrix
to follow the steepest descent direction on the quantum-state manifold~\cite{Amari_1998, Stokes_2020_quantum, James_mlr_2020}. The
parameters-update rule for QNGD is
\begin{equation}
    \boldsymbol{\theta}_{t+1} = \boldsymbol{\theta}_t -
\eta\mathcal{G}^{-1}(\boldsymbol{\theta}_t)\nabla\mathcal{L}%
(\boldsymbol{\theta}_t),
    \label{QNGD}
\end{equation}
where $\mathcal{G} = \mathcal{F}/4$ is the Fubini-Study metric for pure
states~\cite{Provost_CMP_1980, Stokes_2020_quantum} and $\mathcal{G}^{-1}$ is
the inverse of the metric. The schematic QNGD workflow diagram is shown in
Fig.~\ref{loop}. The hybrid quantum-classical algorithm needs adaptive
operations that exchange the information between the quantum circuits and the
classical computer. It should be noted that QNGD is a first-order Riemannian
optimization method, as it involves computing directions in the quantum-state space and then translating them back to the parameter space before taking a
step~\cite{Halla_2025_ps, James_mlr_2020, andre_2025_arxiv}. Therefore, the step
size $\eta$ should be chosen sufficiently small. It has been shown that the
optimization paths that QNGD takes are more aligned with the underlying geometry
of quantum states than the other strategies~\cite{Wierichs_2020_prr}.

\begin{figure}[t]
  \centering
  \includegraphics[width=8.5cm]{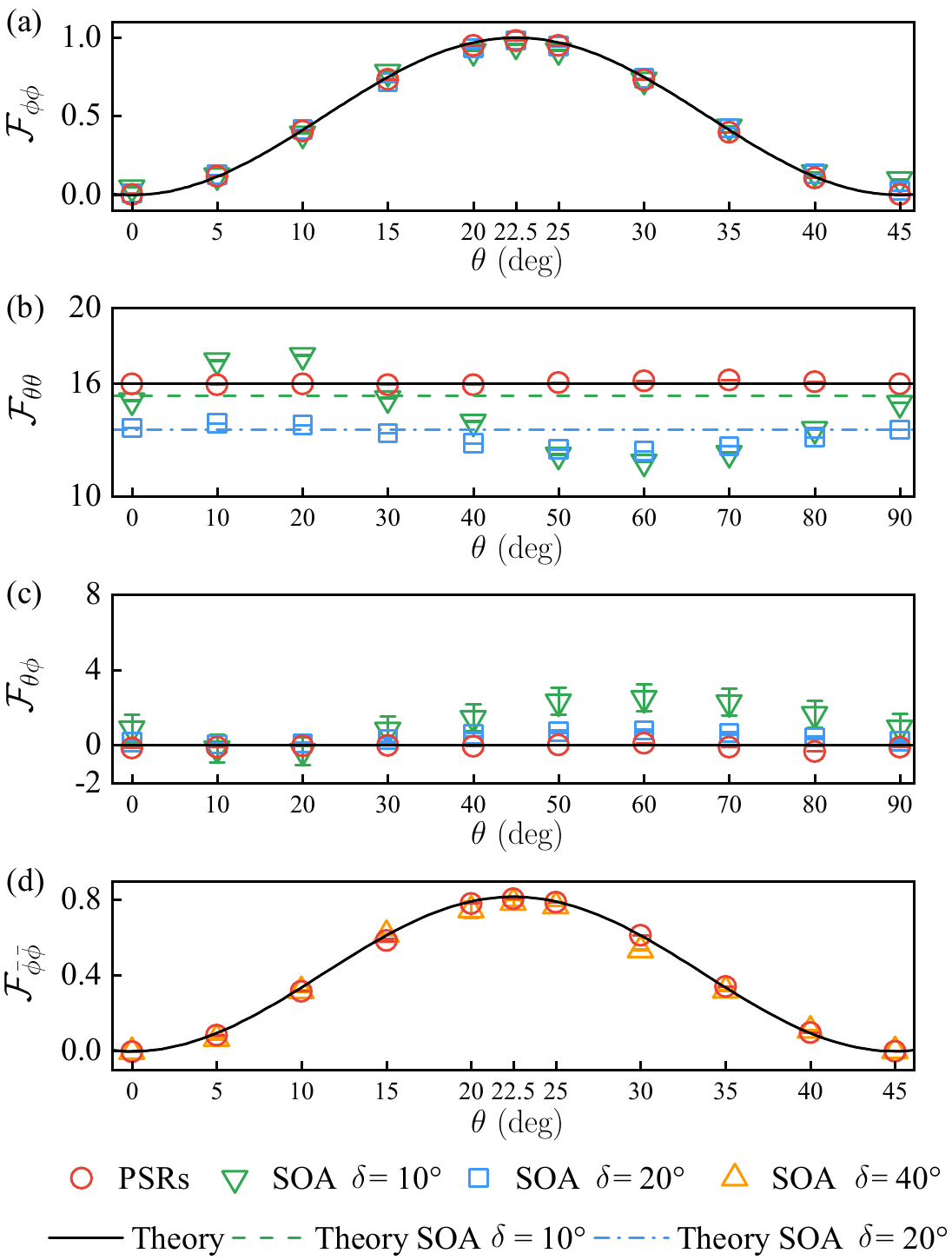}
  \caption{Experimental results with different measurement protocols. (a)--(c) Pure
state QFI matrix experimental results measured by PSRs and SOA. For the SOA, we set the
parameter perturbations to $\delta = 10^\circ$ and $20^\circ$. For
$\mathcal{F}_{\theta\theta}$, as shown in (b), we give the theory values
attained by SOA. (d) Phase-damping state phase parameter QFI measurement results
by PSRs and SOA with the perturbation set as $\delta = 40^\circ$.
In (a)--(c) error bars represent one standard
deviation of the QFI estimates from 20 independent repetitions,
with each required overlap acquired for 10~s per repetition.
In (d) each of the three required overlaps was acquired three
times for 250~s per acquisition. Error bars show the standard
deviation of the 27 QFI values obtained from all
$3\times3\times3$ combinations of these overlap measurements. Acquisition and
budget details are
provided in Appendixes~\ref{si:E} and~\ref{si:I} of SM~\cite{si}.
}
  \label{result1}
\end{figure}

\section{Experiment\label{experiment}}
Figure~\ref{fig:optical_setup}(a) shows the quantum circuit where unitary
operations $U(\theta_1,\phi_1)$ and $U(\theta_2,\phi_2)$ prepare the two-qubit
state and then project it on the Schur basis to measure the overlaps. The
corresponding optical setup is shown in Fig.~\ref{fig:optical_setup}(b), consisting of single-photon preparation,
parametrized quantum-state preparation, and overlap measurement. As shown in
Fig.~\ref{fig:optical_setup}(b), we encoded the two-qubit states on the
polarization and path degrees of freedom of single photons,
$|\Psi\rangle=|\psi(\theta_1,\phi_1)\rangle|\varphi(\theta_2,\phi_2)\rangle=%
[\cos(2\theta_1)\ket{\downarrow}+\text{e}^{i\phi_1}\sin(2\theta_1)%
\ket{\uparrow}]\otimes[\cos(2\theta_2)|H\rangle+\text{e}^{i\phi_2}%
\sin(2\theta_2)|V\rangle]$ to measure the overlap
$\mathcal{O}=\left|\langle\varphi(\theta_2,\phi_2)|\psi(\theta_1,\phi_1)%
\rangle\right|^2$, where $\ket{\downarrow}$ and $\ket{\uparrow}$ denote the lower
and upper path and $|H\rangle$ and $|V\rangle$ denote the horizontal and vertical
polarization of the photons. The parametrization process was realized by two
groups of the electronically controlled half waveplate and liquid-crystal variable retarder (LCVR). Then we projected the joint state
$|\Psi\rangle$ on the complete Schur basis $\{\ket{\downarrow H},
\frac{1}{\sqrt{2}}(\ket{\uparrow H}-\ket{\downarrow V}),
\frac{1}{\sqrt{2}}(\ket{\uparrow H}+\ket{\downarrow V}), \ket{\uparrow
V}\}$~\cite{Zhan_2025_light}. These four projection results correspond to
detectors D1--D4, respectively, as shown in Fig.~\ref{fig:optical_setup}(b). The
overlap can be \mbox{obtained by}
\begin{equation}
\mathcal{O} = p_{1}-p_{2}+p_{3}+p_{4},
\label{8}
\end{equation}
where $p_i = \frac{C_{0i}}{\sum_{j = 1}^4C_{0j}}$, with $C_{0i}$ the
coincidence photon number between the $i$th detector and the heralding detector
D0 (see Appendix~\ref{si:E} of SM~\cite{si}).

We used two methods to measure QFI matrix in the experiment: SOA and PSRs. For
pure states, the results of the experimentally measured QFI matrix are shown in
Figs.~\ref{result1}(a)--\ref{result1}(c), which show the experimentally measured values of
$\mathcal{F}_{\phi\phi}$, $\mathcal{F}_{\theta\theta}$, and the nondiagonal term
$\mathcal{F}_{\theta\phi}$. We perturbed the
parameters with $\delta = 10^\circ$ and $20^\circ$, respectively, for the SOA. The $\mathcal{F}_{\theta\theta}$ measurement results, as shown in
Fig.~\ref{result1}(b), clearly illustrate the fundamental trade-off of the SOA
method: The larger perturbation ($\delta=20^\circ$) suffers from a significant
approximation error, while the smaller perturbation ($\delta=10^\circ$) suffers
from the amplified experimental error, consistent with our analysis in
Appendix~\ref{si:J} of SM~\cite{si}. Parameter-shift rules avoid experimental error amplification and
approximation with a rigorous measurement. Consequently, the PSR-based estimates
agree better with the theoretical values than the SOA-based estimates.

It is worth mentioning that Eq.~\eqref{8} is universal and it can also be
applied to the calculation of the mixed states overlap
$\operatorname{Tr}(\rho\sigma)$. We prepared the mixed states with the phase-damping channel in the experiment. The phase-damping channel can be realized in
our setup by adding a random phase with Gaussian distribution
$\mathcal{P}(\phi)=\frac{1}{\sqrt{4\pi\lambda}}
\exp\left(-\frac{(\phi-\bar{\phi})^2}{4\lambda}\right)$ by the LCVR, where
$\bar{\phi}$ is the mean of the Gaussian distribution and $\lambda$ is the phase-damping parameter. Therefore, with the $|\psi(\theta_1,\phi_1)\rangle$ and
$|\varphi(\theta_2,\phi_2)\rangle$ undergoing the phase-damping channel, the
off-diagonal elements of the density matrix decay exponentially with
$e^{-\lambda}$ and we denote these two mixed states by
$\rho(\theta_1,\bar{\phi}_1)$ and $\sigma(\theta_2,\bar{\phi}_2)$. Because the
superfidelity is equal to the fidelity for qubit states, the required
mixed-state fidelities can be reconstructed
from the measured overlaps. For the present phase-damped family,
an analytical Bloch-vector calculation gives
$\mathcal{F}_{\theta\theta}=16$,
$\mathcal{F}_{\theta\bar{\phi}}=0$, and
$\mathcal{F}_{\bar{\phi}\bar{\phi}}
=e^{-2\lambda}\sin^{2}4\theta$
(see Appendix~\ref{si:C} of SM~\cite{si}). In the mixed-state experiment, $\theta$ and
$\lambda$ were held fixed and only the mean phase $\bar{\phi}$
was shifted. We therefore experimentally evaluated only
$\mathcal{F}_{\bar{\phi}\bar{\phi}}$, for which the phase-direction
PSR remains exact. We assess the phase-damping states when $\lambda=0.1$ for the
QFI related to the phase parameter utilizing PSRs and SOA. For the SOA, the angle
$\delta$ is adjusted to $40^\circ$ to mitigate the amplification of experimental
errors, due to the requirement of measuring three overlaps
$\operatorname{Tr}(\rho\sigma)$, $\operatorname{Tr}(\rho^2)$, and
$\operatorname{Tr}(\sigma^2)$, which inevitably contributes to experimental
uncertainty when determining fidelity (superfidelity). The results are shown in
Fig.~\ref{result1}(d) and the approximation error can be neglected even with
the relatively large perturbation value $\delta = 40^\circ$, as can be seen in
Appendix~\ref{si:J} of SM~\cite{si}. For the QFI measurements in Fig.~\ref{result1},
the cumulative acquisition time for each required fidelity
setting was $20\times10=200$~s for pure states and
$3\times3\times250=2250$~s for phase-damped mixed states.
Detailed measurement budget analysis is given in Appendix~\ref{si:I} of SM~\cite{si}.

\begin{figure}[t]
  \centering
  \includegraphics[width=6.5cm]{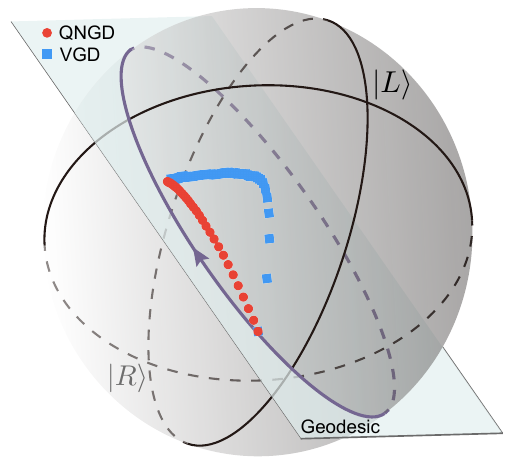}
  \caption{
Evolution trajectories of the quantum state under VGD and QNGD on the Bloch
sphere.
Here $|R\rangle=\frac{1}{\sqrt{2}}(|0\rangle+i|1\rangle)$ and
$|L\rangle=\frac{1}{\sqrt{2}}(|0\rangle-i|1\rangle)$.
A plane passing through the center of the Bloch sphere defines a great circle on
the surface,
corresponding to a geodesic.
The QNGD trajectory follows this geodesic more closely than the VGD trajectory.
}
  \label{result3}
\end{figure}

Once we have rigorously measured QFI matrix by PSRs, we applied it to perform
the QNGD algorithm. For simplicity, we chose the fidelity function
$f(\theta,\phi;\theta_0,\phi_0)$, which is a common choice in quantum
information tasks~\cite{Cerezo_2020_quantum, wang_experimental_2023}, as the
cost function, where $\theta$ and $\phi$ are the update parameters and $\theta_0$ and $\phi_0$ are fixed and randomly chosen target parameters, which are not supplied
to the classical optimizer. The task is to evolve the quantum state
$|\psi(\theta,\phi)\rangle$ to the extent that
$f(\theta,\phi;\theta_0,\phi_0)=1$, which is a gradient ascent problem. To find
the state $|\psi(\theta,\phi)\rangle$, the iterative parameter update rule for
VGD is $\boldsymbol{\theta}_{t+1} = \boldsymbol{\theta}_t+ \eta\nabla
f(\boldsymbol{\theta}_t)$, while the rule is modified as
$\boldsymbol{\theta}_{t+1} = \boldsymbol{\theta}_t+ \eta\mathcal{G}^{-1}\nabla
f(\boldsymbol{\theta}_t)$ for the natural gradient, where the metric is directly
inverted in the experiment. Besides the QFI matrix, we also need to measure the
cost function's gradient. In the experiment, we adopted the PSRs to measure the
QFI matrix proportional to the second derivative of the fidelity, and then we
can directly measure the gradient of the fidelity in this optical setup
in Fig.~\ref{fig:optical_setup} without any modification:
\begingroup
\thinmuskip=2mu \medmuskip=2mu \thickmuskip=3mu
\begin{equation}
\begin{aligned}
\frac{\partial f}{\partial \theta} &= 2\left[f(\theta+\frac{\pi}{8},\phi;
\theta_0,\phi_0)-f(\theta-\frac{\pi}{8},\phi; \theta_0,\phi_0)\right],\\
\frac{\partial f}{\partial \phi} &= \frac{1}{2}\left[f(\theta,\phi+%
\frac{\pi}{2}; \theta_0,\phi_0)-f(\theta,\phi-\frac{\pi}{2};
\theta_0,\phi_0)\right].
\end{aligned}
\label{10}
\end{equation}
\endgroup

\begin{figure}[t]
  \centering
  \includegraphics[width=8.5cm]{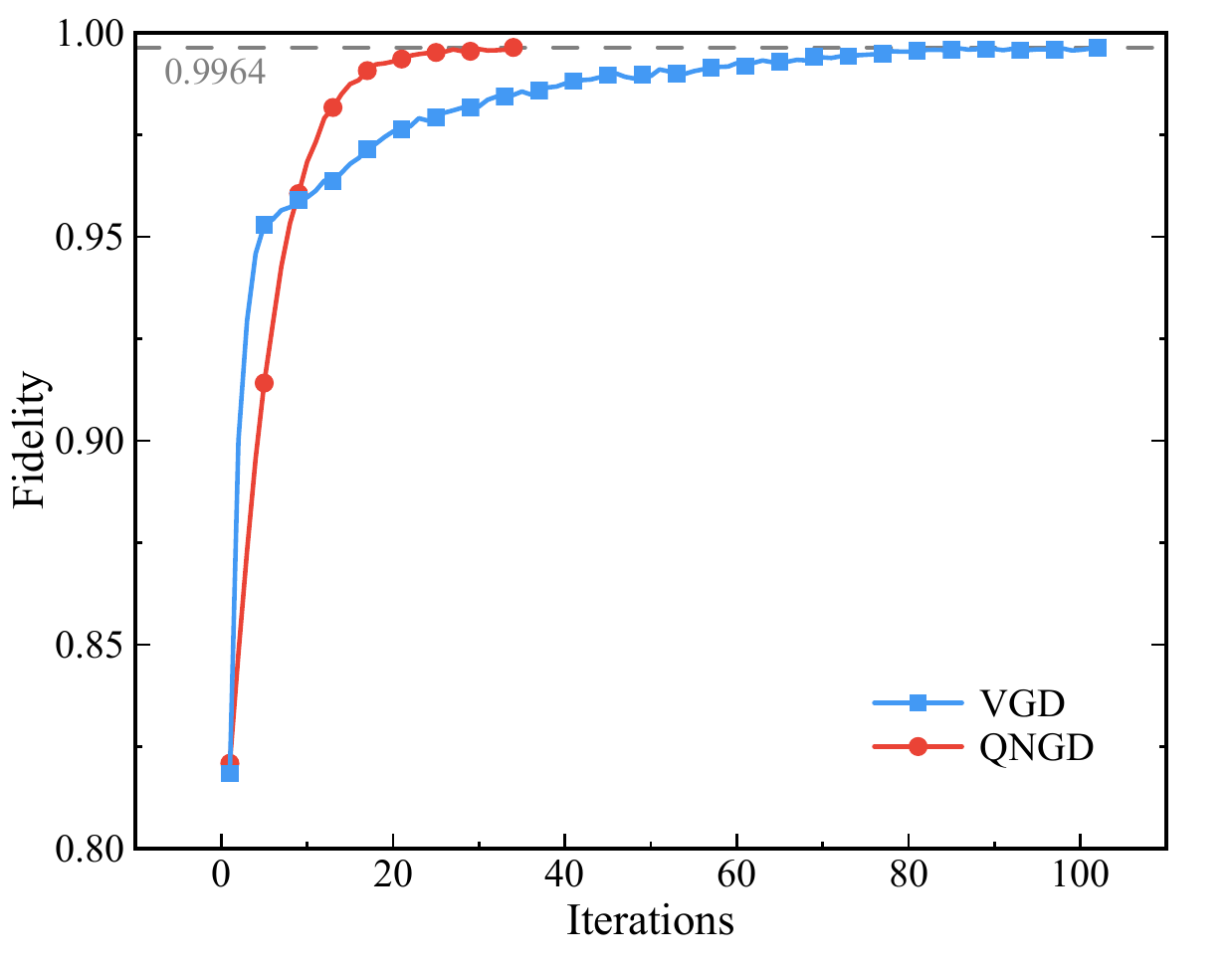}
  \caption{Experimental fidelity convergence under VGD and QNGD at
the common step size $\eta=0.06$.
The two methods reach a measured fidelity of approximately
$0.9964$ after 102 and 34 updates, respectively.}
  \label{result4}
\end{figure}
\begin{figure*}[t]
  \centering
  \includegraphics[width=0.90\linewidth]{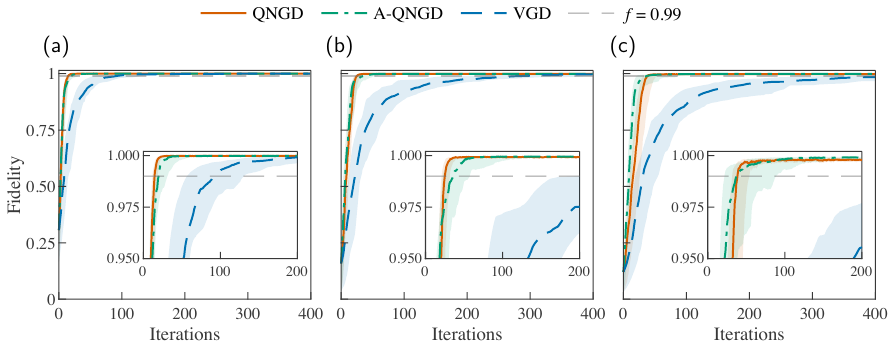}
\caption{
Finite-shot convergence comparison among QNGD, A-QNGD, and
VGD for (a) \(n=3\), (b) \(n=6\), and (c) \(n=9\). Each shifted-fidelity setting uses
\(N_{\mathrm{shot}}=1000\) effective two-copy measurement trials. The curves and
shaded regions denote the ensemble
medians and pointwise interquartile ranges, respectively, over
30 randomly generated initial-target state pairs and three
independent finite-shot realizations per pair. The ordinate is
the exact fidelity of the state obtained after each finite-shot
parameter update. All methods use the common step size
\(\eta=0.1\).
The insets show iterations \(0\)--\(200\) on an expanded
fidelity scale from \(0.950\) to \(1.002\).
}
  \label{fig:qunit}
\end{figure*}

Based on Eqs.~\eqref{7} and~\eqref{10}, we experimentally implemented both VGD
and QNGD in a single optical setup and compared their convergence behavior. The
step size was fixed at $\eta=0.06$. The target state was prepared as
$|\varphi(\theta_0,\phi_0)\rangle=\cos(2\theta_0)|H\rangle+\mathrm{e}^{i\phi_0}%
\sin(2\theta_0)|V\rangle$,
with $\theta_0=\pi/3$ and $\phi_0=\pi/6$. The initial state was chosen as
$|\psi(\theta_i,\phi_i)\rangle$, with $\theta_i=7\pi/9$ and $\phi_i=\pi/3$, as
shown in Fig.~\ref{result3}. The QNGD trajectory follows approximately the
geodesic on the Bloch sphere. The small deviation between the experimentally
observed QNGD trajectory and the ideal geodesic can be attributed primarily to
experimental measurement errors and to the fact that QNGD itself is based on a
first-order approximation~\cite{Halla_2025_ps, andre_2025_arxiv}.

Compared with VGD, which requires 102 iterations to reach the endpoint fidelity
of approximately $0.9964$, QNGD reduces the required number of iterations to 34,
as shown in Fig.~\ref{result4}. The fidelity $f =
\left|\langle\psi(\theta_e,\phi_e)|\varphi(\theta_0,\phi_0)\rangle\right|^2$,
where $\theta_e$ and $\phi_e$ denote the endpoint parameters, reaches $0.9964$
for both VGD and QNGD iterative protocols. Each QNGD update required six
fidelity evaluations to estimate
the QFI matrix and four additional fidelity evaluations to
estimate the objective-function gradient.
Each VGD update required only the four fidelity evaluations
for the gradient.
Including one additional unshifted-fidelity measurement after
each update for monitoring the optimization, the cumulative
numbers of fidelity settings were
\(34\times11=374\) for QNGD and \(102\times5=510\) for VGD.
Each setting in these closed-loop optimization runs was
acquired once for 10~s. The corresponding cumulative
integration times were therefore 3740~s (62.3~min) for QNGD
and 5100~s (85~min) for VGD, counting measurements after
each update through the common target fidelity.
Thus, QNGD reduced the iteration count by a factor of \(3\) and the cumulative
integration time
by approximately \(26.7\% \) in this experiment. A detailed accounting is
provided
in Appendix~\ref{si:I} of SM~\cite{si}.

Whether the qubit advantage persists at higher dimensions
depends on the balance between faster convergence and the
additional measurements required to estimate the metric~
\cite{Koczor_2022_pra,van_2021_prx,Haug_PRXQuantum_2021}.
We test this balance below.

\section{Simulations of QNGD for higher dimensions}

We simulated state-fidelity optimization for $n=3,6,$ and $9$
using QNGD, A-QNGD, and VGD. Each shifted-fidelity setting was evaluated using
$N_{\mathrm{shot}}=1000$ effective two-copy trials.
For QNGD, both the complete QFI matrix and the objective
gradient were estimated from finite-shot PSRs. A-QNGD retained
only the estimated diagonal QFI elements, reducing the
metric-estimation cost from \(O(n^2)\) to \(O(n)\), whereas VGD
used only the finite-shot objective gradient. The finite-shot QFI estimates were
symmetrized, converted to
the metric \(\mathcal{G}=\mathcal{F}/4\), and regularized by
eigenvalue clipping before inversion. For each dimension, the three methods were
evaluated using the same 30 randomly generated initial-target state pairs and
three
independent finite-shot realizations per pair, giving 90
trajectories per method. To quantify convergence, we define the first-passage
iteration count as the number of parameter updates required for an individual
trajectory to first reach \(f\geq0.99\). The curves and shaded regions in
Fig.~\ref{fig:qunit} show the ensemble medians and pointwise
interquartile ranges, respectively. The simulation details can be found in
Appendix~\ref{si:G} of SM~\cite{si}.

At the common learning rate \(\eta=0.1\), QNGD has the smaller median
first-passage iteration count for \(n=3\) and \(6\). For \(n=9\), QNGD and
A-QNGD exhibit comparable median convergence, with A-QNGD yielding a slightly
smaller median first-passage count, \(37.5\) compared with \(39\) for QNGD, but
a substantially broader interquartile interval. The learning-rate scan presented
in Appendix~\ref{si:H} of SM~\cite{si} shows that this slight median crossover persists
over part of the moderate-to-large learning-rate range, whereas full-QFI QNGD is
faster at smaller learning rates. Both natural gradient methods nevertheless
remain substantially faster than VGD throughout the commonly resolved
learning-rate range.

When the resource cost is quantified by
the cumulative number of fidelity evaluations required to first reach
$f\geq0.99$, full-QFI QNGD requires a lower median budget than
VGD for \(n=3\), but a higher budget for \(n=6\) and \(9\).
In our fixed-shot protocol, the complete QFI matrix is
reconstructed at every update using the same
\(N_{\mathrm{shot}}\) for each shifted-fidelity setting.
Because the fidelity gradient requires \(O(n)\) settings whereas
full-QFI estimation requires \(O(n^2)\), the per-update metric
overhead becomes increasingly important as the dimension grows.
A-QNGD provides a more favorable trade-off: It retains most of
the iteration-count improvement while reducing the
metric-estimation overhead to \(O(n)\), and it requires fewer
total fidelity evaluations than VGD for all three tested
dimensions. This dimension-dependent behavior does not
contradict previous asymptotic analyses, which consider
precision-optimized or nonuniform sample allocation and
Hamiltonian objectives whose gradient-estimation cost may itself
increase with system size~\cite{van_2021_prx}. A detailed
comparison of the measurement budgets is provided in
Appendix~\ref{si:I} of SM~\cite{si}.

\section{Conclusion\label{conclusion}}
In this work we developed a specific parametrization framework that extends
PSR-based QFI matrix estimation to arbitrary-dimensional pure states. To
demonstrate the feasibility of the proposal, we experimentally realized this
robust framework to measure the QFI matrix using PSRs for a qubit state,
outperforming SOAs. Our results reveal that PSRs achieve superior accuracy by
circumventing the high-order approximations inherent to SOAs, which introduce
systematic errors and amplify experimental uncertainties dramatically.
Furthermore, for a phase-damped qubit, we derived and
experimentally validated the exact phase-direction PSR for the
mean-phase QFI at fixed damping strength. For this measured
parameter direction, the PSR-based estimate showed better
agreement with the theoretical QFI than the SOA-based estimate. Leveraging the
PSR-based QFI estimates, we implemented QNGD in a closed-loop optimization and
benchmarked it against VGD. In the qubit experiment, QNGD reached the fidelity
\(f\simeq0.9964\) in 34 iterations, compared with 102 for VGD, while reducing
the cumulative integration time by approximately \(26.7\%\). Finite-shot
simulations for \(n=3,6,\) and \(9\) show that QNGD reduces the iteration count.
In the fixed-shot protocol studied here, this reduction compensates for the
full-metric estimation cost at \(n=3\), but not at \(n=6\) or \(9\). A-QNGD
reduces this overhead to
\(O(n)\), retains much of the convergence improvement, and
requires fewer total fidelity evaluations than VGD for
\(n=3,6,\) and \(9\).

Our method is hardware efficient and naturally extensible. For
higher-dimensional states, overlaps can be acquired through the {\small SWAP} test
(Hong-Ou-Mandel interference) without resorting to full tomography in the
enlarged Hilbert space, and thereby it can reduce the classical postprocessing
overhead. Our work establishes PSRs as a versatile and rigorous tool for QFI
matrix measurement, with immediate applications in quantum sensing, error
mitigation, and variational algorithms. The demonstrated synergy between precise
QFI matrix estimation and accelerated optimization opens avenues for
quantum-enhanced solutions to classically intractable problems, advancing the
frontier of quantum technologies.

\section*{Acknowledgments}
This work was supported by the Fundamental and Interdisciplinary Disciplines
Breakthrough Plan of the Ministry of Education of China (Grant No.~JYB2025XDXM105),
the Quantum Science and Technology--National Science and Technology Major Project
(Grant No.~2024ZD0300900), the National Natural Science Foundation of China
(Grants No.~12347104, No.~U24A2017, No.~12461160276, and No.~12504418), and
the Natural Science Foundation of Jiangsu Province (Grants No.~BK20243060 and
No.~BK20233001).

\section*{Data availability}
The data are available from the authors upon reasonable request.

\section*{Conflicts of interest}
Authors declare no conflict of interest.

%

\onecolumngrid
\clearpage
\appendix
\setcounter{figure}{0}
\setcounter{table}{0}
\renewcommand{\thefigure}{S\arabic{figure}}
\renewcommand{\thetable}{S\arabic{table}}
\renewcommand{\theequation}{\Alph{section}\arabic{equation}}
\renewcommand{\theHsection}{SM.\Alph{section}}
\renewcommand{\theHsubsection}{\theHsection.\arabic{subsection}}
\renewcommand{\theHequation}{\theHsection.\arabic{equation}}
\renewcommand{\theHfigure}{SM.\arabic{figure}}
\renewcommand{\theHtable}{SM.\arabic{table}}

\hypertarget{supplement}{}
\pdfbookmark[0]{Supplemental Material}{supplement-title}
\begin{center}
  {\Large\bfseries Supplemental Material\par}
  \vspace{5pt}
  {\large\bfseries Exact realization of quantum natural gradient descent by directly\\
  measuring the quantum Fisher information matrix\par}
  \vspace{5pt}
  Qian Xie, Ben Wang, Qianyi Wang, and Lijian Zhang
\end{center}

\section{SOA derivation}
\label{si:A}
To determine all elements of the QFI matrix, we first consider an infinitesimal
perturbation $\delta\to 0$ to a single parameter $\theta_\mu$. As given by Eq.~\eqref{1} in the main text, this perturbation relates the Bures distance to the QFI
matrix diagonal element $\mathcal{F}_{\mu\mu}$
\begin{equation}
    \mathrm{d}_{\mathrm{B}}^{2}\left(\rho(\boldsymbol{\theta}),%
\rho(\boldsymbol{\theta}+\delta\boldsymbol{e}_\mu)\right)
=\frac{1}{4}\mathcal{F}_{\mu\mu}\delta^2+o(\delta^2),
\end{equation}
and the diagonal element of the QFI matrix can be written as
\begin{equation}
\begin{aligned}
\mathcal{F}_{\mu\mu}
&=
\lim_{\delta\to 0}
4\frac{
2-2\sqrt{
f\!\left(
\boldsymbol{\theta};
\boldsymbol{\theta}+\delta\boldsymbol{e}_\mu
\right)
}
}{\delta^2}
\\
&=
\lim_{\delta\to 0}
4\frac{
2-2f\!\left(
\boldsymbol{\theta};
\boldsymbol{\theta}+\delta\boldsymbol{e}_\mu
\right)
}{
\left[
1+\sqrt{
f\!\left(
\boldsymbol{\theta};
\boldsymbol{\theta}+\delta\boldsymbol{e}_\mu
\right)
}
\right]\delta^2
}
\\
&=
\lim_{\delta\to 0}
4\frac{
1-f\!\left(
\boldsymbol{\theta};
\boldsymbol{\theta}+\delta\boldsymbol{e}_\mu
\right)
}{\delta^2}.
\end{aligned}
\end{equation}
This procedure can be extended to find the off-diagonal elements. If two
parameters, $\theta_\mu$ and $\theta_\nu$, are simultaneously perturbed by
$\delta \to 0$
\begin{equation}
\mathrm{d}_{\mathrm{B}}^{2}\left(\rho(\boldsymbol{\theta}),%
\rho(\boldsymbol{\theta}+\delta\boldsymbol{e}_\mu+\delta\boldsymbol{e}_\nu)%
\right)  =\frac{1}{4}
(\mathcal{F}_{\mu\mu}+2\mathcal{F}_{\mu\nu}
+\mathcal{F}_{\nu\nu})\delta^2+o(\delta^2).
\end{equation}
The off-diagonal elements of the QFI matrix can be calculated with the knowledge
of the diagonal elements
\begin{equation}
    \mathcal{F}_{\mu\nu}= \lim_{\delta\to
0}2\frac{1-f\left(\boldsymbol{\theta};\boldsymbol{\theta}+\delta\boldsymbol{e}%
_\mu+\delta\boldsymbol{e}_\nu\right)}{\delta^2 } -
\frac{\mathcal{F}_{\mu\mu}+\mathcal{F}_{\nu\nu}}{2}.
\end{equation}
\label{ap1}
\section{Equivalence of the Bures and Sine distance
Hessians for QFI evaluation}
\label{si:B}
\label{ap2}
Fidelity is one measure of the closeness of two quantum states. Due to this
characteristic, several definitions of state distance are based on fidelity. The
most widely known one is the Bures distance, which is defined as
\begin{equation}
d_{\mathrm{B}}^{2}\left(\rho,\sigma\right) =
2-2\sqrt{f\left(\rho,\sigma\right)}.
\label{a1}
\end{equation}
{Exact parameter-shift rules apply to functions with a finite Fourier spectrum
in the shifted parameter. For the pure-state ansatz considered in the main text,
the fidelity $f\left(\boldsymbol{\theta};\boldsymbol{\theta}+%
\boldsymbol{\delta}\right)$ has this finite-frequency structure. In contrast,
the square root in the Bures distance does not generally preserve the finite
Fourier spectrum of the fidelity. We therefore introduce the Sine distance}
\begin{equation}
d_{\mathrm{S}}^{2}\left(\rho,\sigma\right) = 1-f\left(\rho,\sigma\right),
\label{a2}
\end{equation}
{which preserves the frequency structure of the fidelity. To use
$d_{\mathrm{S}}^{2}$ for QFI evaluation, we now show that $d_{\mathrm{B}}^{2}$
and $d_{\mathrm{S}}^{2}$ have identical Hessians at the point
$\boldsymbol{\delta}=0$.} For a smooth state family of locally constant rank,
the QFI matrix is obtained from the local Hessian as follows
\begin{equation}
    \begin{aligned}
\mathcal{F}_{\mu\nu}
&=\left.2\frac{\partial^{2}}{\partial\delta_\mu\partial\delta_\nu}\left[2-%
2\sqrt{f\left(\boldsymbol{\theta};\boldsymbol{\theta}+\boldsymbol{\delta}%
\right)}\right]\right|_{\boldsymbol{\delta}=\boldsymbol{0}}\\
&=\left.\left\{\left[f\left(\boldsymbol{\theta};\boldsymbol{\theta}+%
\boldsymbol{\delta}\right)\right]^{-\frac{3}{2}}\frac{\partial
f\left(\boldsymbol{\theta};\boldsymbol{\theta}+\boldsymbol{\delta}\right)}%
{\partial\delta_\mu}\frac{\partial f\left(\boldsymbol{\theta}%
;\boldsymbol{\theta}+\boldsymbol{\delta}\right)}{\partial\delta_\nu}-%
2\left[f\left(\boldsymbol{\theta};\boldsymbol{\theta}+\boldsymbol{\delta}%
\right)\right]^{-\frac{1}{2}}\frac{\partial^{2}f\left(\boldsymbol{\theta}%
;\boldsymbol{\theta}+\boldsymbol{\delta}\right)}%
{\partial\delta_\mu\partial\delta_\nu}\right\}\right|_{\boldsymbol{\delta}=%
\boldsymbol{0}}\\
&=\left.\frac{\partial f\left(\boldsymbol{\theta};\boldsymbol{\theta}+%
\boldsymbol{\delta}\right)}{\partial\delta_\mu}\frac{\partial
f\left(\boldsymbol{\theta};\boldsymbol{\theta}+\boldsymbol{\delta}\right)}%
{\partial\delta_\nu}\right|_{\boldsymbol{\delta}=\boldsymbol{0}}-%
\left.2\frac{\partial^{2}f\left(\boldsymbol{\theta};\boldsymbol{\theta}+%
\boldsymbol{\delta}\right)}{\partial\delta_\mu\partial\delta_\nu}%
\right|_{\boldsymbol{\delta}=\boldsymbol{0}}\\
&=-\left.2\frac{\partial^{2}f\left(\boldsymbol{\theta};\boldsymbol{\theta}+%
\boldsymbol{\delta}\right)}{\partial\delta_\mu\partial\delta_\nu}%
\right|_{\boldsymbol{\delta}=\boldsymbol{0}}\\
&=\left.2\frac{\partial^{2}}{\partial\delta_\mu\partial\delta_\nu}d_{\mathrm{S}%
}^{2}\left(\rho(\boldsymbol{\theta}),
\rho(\boldsymbol{\theta}+\boldsymbol{\delta})\right)%
\right|_{\boldsymbol{\delta}=\boldsymbol{0}},
\end{aligned}
\label{a3}
\end{equation}
where
\begin{equation}
    \left.\frac{\partial f\left(\boldsymbol{\theta};\boldsymbol{\theta}+%
\boldsymbol{\delta}\right)}{\partial \delta_\mu}\right|_{ \boldsymbol{\delta}=0}
= \left.\frac{\partial f\left(\boldsymbol{\theta};\boldsymbol{\theta}+%
\boldsymbol{\delta}\right)}{\partial \delta_\nu}\right|_{ \boldsymbol{\delta}=0}
=0.
\end{equation}
{Therefore, for a state family whose fidelity is twice differentiable at
$\boldsymbol{\delta}=0$, the squared Bures and Sine distances yield the same
local Hessian and hence the same QFI matrix.} We can use Eq.~\eqref{a2} as a
substitute to cut off the measurement complexity of using PSRs to calculate the
QFI matrix.

\section{Preparation of the pure state and phase damping state and calculation
of the QFI matrix}
\label{si:C}
\label{ap3}
In our experiment, we heralded the single photons and encoded the parameters on
the polarization and path DoF. In our scheme, we parameterize the qubit as
$|\psi(\theta,\phi)\rangle = \cos(2\theta)|H\rangle+\text{e}^{i\phi}%
\sin(2\theta)|V\rangle$, where $\theta$, $\phi$ are the state parameters. The
QFI matrix can be calculated by
\begin{equation}
\label{eq:exact-pure-state-qfi-reference}
\mathcal{F}_{\mu\nu}=4\operatorname{Re}%
\left[\langle\partial_\mu\psi|\partial_\nu\psi\rangle-%
\langle\partial_\mu\psi|\psi\rangle\langle\psi|\partial_\nu\psi\rangle\right],
\end{equation}
where \(\mu,\nu\in\{\theta,\phi\}\), with
\(\partial_\theta\equiv\frac{\partial}{\partial\theta},
\partial_\phi\equiv\frac{\partial}{\partial\phi}\). We  then obtain
\begin{equation}
\mathcal{F} = \left[\begin{array}{cc}
\mathcal{F}_{\theta\theta} &\mathcal{F}_{\theta\phi} \\
\mathcal{F}_{\phi\theta}  & \mathcal{F}_{\phi\phi}
\end{array}\right]=\left[\begin{array}{cc}
16 & 0 \\
0  & \sin^{2}(4\theta)
\end{array}\right].
\end{equation}

{In addition to the pure-state QFI measurements, we experimentally
determine the QFI associated with the mean phase $\bar{\phi}$ of
the phase-damped qubit, which can be realized by adding a random phase with
Gaussian distribution with average $\bar{\phi}$ and variance $2\lambda$, where
$\lambda$ is the phase damping parameter.} Therefore, the phase damping state
can be written as
\begin{equation}
    \rho(\theta,\bar{\phi}) = \frac{1}{\sqrt{4\pi\lambda}}\int^{\infty}_{-%
\infty} \exp\left(-\frac{(\phi^\prime-\bar{\phi})^2}{4\lambda}\right)%
|\psi(\theta,\phi^\prime)\rangle \langle \psi(\theta,\phi^\prime)| d\phi^\prime.
    \label{phsdamping}
\end{equation}
The diagonal elements of the phase damping states stay unchanged with the pure
states, and the phase term of the off-diagonal elements is substituted with the
average phase $\bar{\phi}$, and the amplitude is attenuated by the factor
$\text{e}^{-\lambda}$, that is
\begin{equation}
    \rho(\theta,\bar{\phi}) = \left[\begin{array}{cc}
\cos^{2}(2\theta) & \cos(2\theta)\sin(2\theta)
\text{e}^{-i\bar{\phi}}e^{-\lambda} \\
\cos(2\theta)\sin(2\theta) \text{e}^{i\bar{\phi}}e^{-\lambda}  &
\sin^{2}(2\theta)
\end{array}\right].
\label{A3}
\end{equation}
For a single-qubit state, the QFI matrix is most conveniently calculated using
the Bloch vector representation. The phase damping state can be written as
\begin{equation}
    \rho(\theta,\bar{\phi}) = \frac{1}{2}(\mathbf{I} + \vec{r} \cdot
\vec{\sigma}),
\end{equation}
where $\vec{r} = (e^{-\lambda}\sin(4\theta)\cos(\bar{\phi}),
e^{-\lambda}\sin(4\theta)\sin(\bar{\phi}), \cos(4\theta))$ is the Bloch vector,
and $\vec{\sigma}$ is the vector of Pauli matrices. The elements of the QFI
matrix, $\mathcal{F}_{\mu\nu}$, for parameters $\theta_\mu, \theta_\nu$ are
given by the formula for a mixed state ($|\vec{r}|^2 < 1$):
\begin{equation}
    \mathcal{F}_{\mu\nu} = (\partial_\mu \vec{r} \cdot \partial_\nu \vec{r}) +
\frac{(\vec{r} \cdot \partial_\mu \vec{r})(\vec{r} \cdot \partial_\nu
\vec{r})}{1 - |\vec{r}|^2}.
\end{equation}
First, the partial derivatives of $\vec{r}$ with respect to $\theta$ and
$\bar{\phi}$
\begin{equation}
    \begin{aligned}
    \frac{\partial \vec{r}}{\partial \theta} &=
(4e^{-\lambda}\cos(4\theta)\cos(\bar{\phi}),
4e^{-\lambda}\cos(4\theta)\sin(\bar{\phi}), -4\sin(4\theta)), \\
    \frac{\partial \vec{r}}{\partial \bar{\phi}} &=
(-e^{-\lambda}\sin(4\theta)\sin(\bar{\phi}),
e^{-\lambda}\sin(4\theta)\cos(\bar{\phi}), 0).
    \end{aligned}
\end{equation}
{For this phase-damped qubit family, the Bloch-vector calculation
gives $\mathcal{F}_{\theta\theta}=16$, independent of $\lambda$.} The dot
product of the partial derivatives is $\frac{\partial \vec{r}}{\partial \theta}
\cdot \frac{\partial \vec{r}}{\partial \bar{\phi}} = 0$, and $\vec{r} \cdot
\frac{\partial \vec{r}}{\partial \bar{\phi}} = 0$. Both the off-diagonal
elements of the QFI matrix  are zero. The QFI about the average phase
$\bar{\phi}$ can be calculated as
\begin{equation}
    \begin{aligned}
        \mathcal{F}_{\bar{\phi}\bar{\phi}} &= \left|\frac{\partial
\vec{r}}{\partial \bar{\phi}}\right|^2 \\
        &= (-e^{-\lambda}\sin(4\theta)\sin(\bar{\phi}))^2 +
(e^{-\lambda}\sin(4\theta)\cos(\bar{\phi}))^2 \\
        &= e^{-2\lambda}\sin^2(4\theta)(\sin^2(\bar{\phi}) + \cos^2(\bar{\phi}))
\\
        &= e^{-2\lambda}\sin^2(4\theta)
    \end{aligned}
\end{equation}
Therefore, the QFI matrix about the phase damping state is
\begin{equation}
    \mathcal{F} = \begin{bmatrix} \mathcal{F}_{\theta\theta} &
\mathcal{F}_{\theta\bar{\phi}} \\ \mathcal{F}_{\bar{\phi}\theta} &
\mathcal{F}_{\bar{\phi}\bar{\phi}} \end{bmatrix}= \begin{bmatrix}
16 & 0 \\
0 & e^{-2\lambda}\sin^2(4\theta)
\end{bmatrix}.
\end{equation}

\section{Derivation of PSR-based QFI matrix estimation for qubit states}
\label{si:D}
\label{ap4}
We consider the pure-state qubit family
$|\psi(\theta,\phi)\rangle
=\cos(2\theta)|H\rangle
+e^{i\phi}\sin(2\theta)|V\rangle$.
For fixed reference parameters $(\theta,\phi)$, the
fidelity between $|\psi(\theta,\phi)\rangle$ and
$|\psi(\theta+\delta_\theta,\phi+\delta_\phi)\rangle$
is
\begin{equation}
    f\!\left(
\theta,\phi;
\theta+\delta_\theta,\phi+\delta_\phi
\right)  = \cos^{2}(2\theta) \cos^{2}(2\theta+2\delta_\theta)+\frac{1}{2}%
\sin(4\theta)\sin(4\theta+4\delta_\theta)\cos(\delta_{\phi})+\sin^{2}(2\theta)
\sin^{2}(2\theta+2\delta_\theta).
\label{D1}
\end{equation}

For a single frequency $\Omega$ function $E(t) = a_0 + a_1\cos(\Omega t) + b_1
\sin(\Omega t)$, its derivative can be computed by the parameter shift rule
\begin{equation}
    E^\prime(t) = \frac{\Omega}{2\sin(\Omega s)}\left[E(t+s)-E(t-s)\right].
\end{equation}
Here, $s$ may be chosen freely provided that
$\sin(\Omega s)\neq0$. For a given set $(\theta,\phi)$, in our parameterized
case, the frequency of the fidelity function is $\Omega_{\delta_\theta} = 4$ and
$\Omega_{\delta_\phi} = 1$ as shown in Eq.~\eqref{D1}. Therefore, we have
\begin{equation}
\begin{aligned}
\frac{\partial f\!\left(
\theta,\phi;
\theta+\delta_\theta,\phi+\delta_\phi
\right)}
{\partial\delta_\theta}
&=2\left[
f\!\left(\theta,\phi;\theta+\delta_\theta+\frac{\pi}{8},\phi+\delta_\phi\right)
-f\!\left(\theta,\phi;\theta+\delta_\theta-\frac{\pi}{8},\phi+\delta_\phi\right)
\right],\\
\frac{\partial f\!\left(
\theta,\phi;
\theta+\delta_\theta,\phi+\delta_\phi
\right)}
{\partial\delta_\phi}
&=\frac{1}{2}\left[
f\!\left(\theta,\phi;\theta+\delta_\theta,\phi+\delta_\phi+\frac{\pi}{2}\right)
-f\!\left(\theta,\phi;\theta+\delta_\theta,\phi+\delta_\phi-\frac{\pi}{2}\right)
\right].
\end{aligned}
\end{equation}
and the second-order partial derivatives of the fidelity function are
\begin{equation}
    \begin{aligned}
        \frac{\partial^2f\left(\theta,\phi;\theta+\delta_\theta,\phi+%
\delta_\phi\right)}{\partial \delta_\theta^2} &=
4\left[f(\theta,\phi;\theta+\delta_\theta+\frac{\pi}{4},\phi+\delta_\phi)-%
2f(\theta,\phi;\theta+\delta_\theta,\phi+\delta_\phi)+f(\theta,\phi;\theta+%
\delta_\theta-\frac{\pi}{4},\phi+\delta_\phi)\right],\\
        \frac{\partial ^2f\left(\theta,\phi;\theta+\delta_\theta,\phi+%
\delta_\phi\right)}{\partial \delta_\phi^2} &=
\frac{1}{4}\left[f(\theta,\phi;\theta+\delta_\theta,\phi+\delta_\phi+\pi)-%
2f(\theta,\phi;\theta+\delta_\theta,\phi+\delta_\phi)+f(\theta,\phi;\theta+%
\delta_\theta,\phi+\delta_\phi-\pi)\right],\\
        \frac{\partial^2 f\left(\theta,\phi;\theta+\delta_\theta,\phi+%
\delta_\phi\right)}{\partial \delta_\theta\partial \delta_\phi} &=
f(\theta,\phi;\theta+\delta_\theta+\frac{\pi}{8},\phi+\delta_\phi+\frac{\pi}{2}%
)- f(\theta,\phi;\theta+\delta_\theta+\frac{\pi}{8},\phi+\delta_\phi-\frac{\pi}%
{2})-\\
        &f(\theta,\phi;\theta+\delta_\theta-\frac{\pi}{8},\phi+\delta_\phi+%
\frac{\pi}{2})+f(\theta,\phi;\theta+\delta_\theta-\frac{\pi}{8},\phi+%
\delta_\phi-\frac{\pi}{2}).
    \end{aligned}
    \label{c5}
\end{equation}
Based on the above equations, we take the limit $\delta_\theta\to 0$, and
$\delta_\phi\to 0$. For this pure-state family, the QFI matrix can be written as
\begin{align}
    \mathcal{F}_{\theta \theta} &= 16 \times  \left[ 1 - f \left( \theta, \phi ;
\theta + \frac{\pi}{4}, \phi \right) \right], \label{pure1} \\
    \mathcal{F}_{\phi \phi} &= 1 - f \left( \theta, \phi; \theta , \phi+\pi
\right), \label{pure2} \\
    \mathcal{F}_{\theta \phi} &= -2 \times \left[ f \left( \theta, \phi;  \theta
+ \frac{\pi}{8}, \phi + \frac{\pi}{2} \right)-f \left( \theta, \phi;  \theta +
\frac{\pi}{8}, \phi - \frac{\pi}{2} \right) \right.  \left. - f \left( \theta,
\phi; \theta - \frac{\pi}{8}, \phi + \frac{\pi}{2}  \right)+ f \left( \theta,
\phi;  \theta - \frac{\pi}{8}, \phi - \frac{\pi}{2}\right)\right].\label{pure3}
\end{align}

{For the phase-damped state introduced in Appendix~\ref{si:C}, the
pure-state finite-shift derivation cannot be extended wholesale
to all parameter directions. For two qubit states, the fidelity
can be calculated by the super-fidelity formula
\begin{equation}
g(\rho,\sigma)
= f(\rho,\sigma) =
\operatorname{Tr}(\rho\sigma)
+
2\sqrt{\det(\rho)\det(\sigma)}.
\end{equation}
For two phase-damped states with the same fixed damping parameter
$\lambda$, a direct calculation gives
\begin{align}
f\!\left(\theta,\bar{\phi};\theta+\delta_{\theta},\bar{\phi}+\delta_{\phi}%
\right)
=
\frac{1}{2}\Bigl\{
&1+\cos(4\theta)
\cos\!\left[4(\theta+\delta_{\theta})\right]
\nonumber\\
&+e^{-2\lambda}\sin(4\theta)
\sin\!\left[4(\theta+\delta_{\theta})\right]
\cos(\delta_{\phi})
\nonumber\\
&+(1-e^{-2\lambda})
\left|
\sin(4\theta)
\sin\!\left[4(\theta+\delta_{\theta})\right]
\right|
\Bigr\}.
\label{eq:mixed-state-fidelity}
\end{align}
The absolute-value term in Eq.~\eqref{eq:mixed-state-fidelity}
prevents the fidelity from being a globally finite-frequency
Fourier function of $\delta_{\theta}$. Consequently, the
pure-state finite-shift expression in Eq.~\eqref{pure1} is not applied to
the $\theta$ direction of the phase-damped mixed-state family.}

{In the mixed-state experiment, $\theta$ and $\lambda$ are fixed
and only the mean phase is shifted. Since
$f\!\left(\theta,\bar{\phi};\theta,\bar{\phi}+\delta_{\phi}\right)$ is a
single-frequency function of $\delta_{\phi}$, we obtain
\begin{equation}
\mathcal{F}_{\bar{\phi}\bar{\phi}}
=1-f\!\left(\theta,\bar{\phi};\theta,\bar{\phi}+\pi\right).
\label{eq:mixed-phase-qfi-psr}
\end{equation}
Thus, the form of Eq.~\eqref{pure2} remains exact for the mean-phase
parameter of the phase-damped qubit. This is the mixed-state PSR
relation used in Fig.~\ref{result1}(d).}

\section{Experimental details}
\label{si:E}
\subsection{Photon source}
A mode-locked Ti:sapphire laser (Mira-HP, Coherent) delivered 150-fs pulses
centered at 830 nm with a repetition rate of 76 MHz. The laser pulses were
frequency doubled in a $\beta$-barium borate ($\beta$-BBO) crystal to generate a
second-harmonic beam at 415 nm. The resulting beam pumped a second $\beta$-BBO
crystal, cut and aligned for type-II beamlike degenerate spontaneous parametric
down-conversion, producing signal--idler photon pairs centered at 830 nm. The
signal and idler photons emerged at different angles and were therefore
spatially separated. After spectral filtering with 3-nm-bandwidth filters, the
two photons were coupled into separate single-mode fibers.

Photons were detected by single-photon counting modules (Excelitas Technologies)
with a nominal detection efficiency of approximately 55\%. The detected counts
are processed by a time tagger (Swabian, Ultra Performance). Coincidence counts
$C_{0i}$ between the heralding detector $D_0$ and the four output detectors
$D_i$ ($i=1,\ldots,4$) were recorded to determine the projection probabilities.
{
The coincidence window was 4~ns.
Each pure-state overlap acquisition used
a 10-s integration window. Each mixed-state overlap
acquisition used a 250-s window covering a sequence of
500 programmed random phases. The repetition counts and
error-bar reconstruction are specified in
Sec.~\ref{sec:experimental-acquisition}.
}
\subsection{State preparation}
The two qubit registers required for the collective overlap measurement were
encoded in the path and polarization degrees of freedom (DoFs) of a heralded
single photon. Taking the input polarization to be $|H\rangle$, each
parameterized qubit state was prepared using an electronically controlled
half-wave plate (E-HWP) followed by a liquid-crystal variable retarder (LCVR).
The optical-axis angle $\theta_k$ of the $k$th HWP controlled the relative
amplitudes, whereas the phase retardance $\phi_k$ introduced by the
corresponding LCVR controlled the relative phase. Ideally, the action of one
HWP--LCVR pair is $  |H\rangle
    \longrightarrow
    \cos(2\theta_k)|H\rangle
    +
    e^{i\phi_k}\sin(2\theta_k)|V\rangle$.
The electronically controlled HWPs were implemented by mounting the wave plates
on Newport PR50PP motorized rotation stages.

The first E-HWP--LCVR pair prepared the state subsequently encoded in the path
DoF. The first LCVR, denoted as LCVR$_1$, was a Thorlabs LCC1113-B and was
positioned before the spatial-mode separation, such that only a single optical
beam passed through its active aperture. After LCVR$_1$, a polarizing beam
displacer (PBD) spatially separated the horizontal- and vertical-polarization
components. Fixed HWPs placed in the two output paths aligned their
polarizations, thereby transferring the polarization superposition to the path
DoF. With the lower and upper paths denoted by $|\downarrow\rangle$ and
$|\uparrow\rangle$, respectively, the state after this conversion can be written
as
\begin{equation}
    |\psi_1(\theta_1,\phi_1)\rangle_{\mathrm{path}}
    \otimes |H\rangle_{\mathrm{pol}}
    =
    \left[
    \cos(2\theta_1)|\downarrow\rangle
    +
    e^{i\phi_1}\sin(2\theta_1)|\uparrow\rangle
    \right]
    \otimes |H\rangle.
\end{equation}

The second E-HWP--LCVR pair was placed after the path state had been prepared
and acted identically on both spatial modes. LCVR$_2$ was a Thorlabs LCC1223-B
with a 20-mm clear aperture, which allowed the two spatially separated beams to
pass through the same retarder. The second pair prepared the polarization qubit
\begin{equation}
    |\psi_2(\theta_2,\phi_2)\rangle_{\mathrm{pol}}
    =
    \cos(2\theta_2)|H\rangle
    +
    e^{i\phi_2}\sin(2\theta_2)|V\rangle.
\end{equation}
The resulting two-register product state was therefore
\begin{equation}
\begin{aligned}
    |\Psi\rangle
    &=
    |\psi_1(\theta_1,\phi_1)\rangle_{\mathrm{path}}
    \otimes
    |\psi_2(\theta_2,\phi_2)\rangle_{\mathrm{pol}}
    \\
    &=
    \left[
    \cos(2\theta_1)|\downarrow\rangle
    +
    e^{i\phi_1}\sin(2\theta_1)|\uparrow\rangle
    \right]
    \otimes
    \left[
    \cos(2\theta_2)|H\rangle
    +
    e^{i\phi_2}\sin(2\theta_2)|V\rangle
    \right].
\end{aligned}
\label{eq:prepared_two_register_state}
\end{equation}
Independent electronic control of the two motorized rotation stages and the two
LCVRs allowed the four parameters
$\{\theta_1,\phi_1,\theta_2,\phi_2\}$ to be programmed for each
fidelity-measurement setting.

\begin{figure}[ht]
  \centering
  \includegraphics[width=15cm]{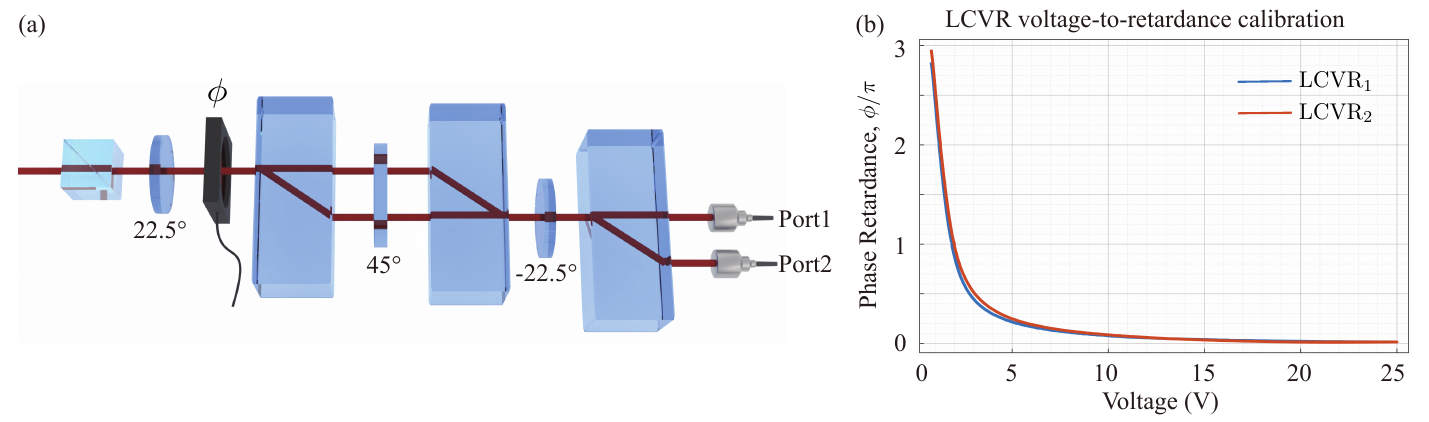}
\caption{
Calibration of the voltage-dependent phase retardance of the two LCVRs.
(a) PBD-based interferometric calibration setup. A HWP oriented at
$22.5^{\circ}$ prepares an equal superposition of horizontal and vertical
polarizations. The voltage-dependent retardance introduced by the LCVR is
converted into complementary photon-count probabilities at Port1 and
Port2 using the interferometric analyzer.
(b) Calibrated phase retardance $\phi/\pi$ as a function of the applied voltage
for LCVR$_1$ (Thorlabs LCC1113-B) and LCVR$_2$ (Thorlabs LCC1223-B) at
830~nm. The two independently determined curves were used as inverse lookup
tables to convert the desired phases into the corresponding driving voltages.
}
  \label{fig-lcvr_calibration}
\end{figure}

Because the voltage-dependent retardance is nonlinear and
device dependent, the two LCVRs were calibrated independently
at 830~nm using the interferometric setup in
Fig.~\ref{fig-lcvr_calibration}(a). During the calibration, the
LCVR under test remained in the optical path throughout the
measurement. Before scanning the driving voltage, the voltage
applied to the LCVR was set to zero and the downstream
interferometer was adjusted such that Port~2 corresponded to the
destructive-interference output. This procedure defined the
zero-phase reference of the calibration and absorbed the static
retardance of the unbiased LCVR, together with any fixed phase
offset of the interferometer, into the reference condition.

The HWP oriented at $22.5^\circ$ prepared an equal superposition
of the horizontal and vertical polarization components. After the
reference condition was established, the interferometer was kept
fixed and only the voltage applied to the LCVR was varied. The
resulting voltage-dependent relative phase is denoted by
$\phi_k(V)$, where $k=1,2$ labels the two LCVRs. With Port~2
defined as the destructive-interference output at the reference
point, the two output probabilities can be written as
\begin{equation}
p_{1}^{(k)}(V)
=
\frac{1}{2}
\left[
1+\mathcal{V}_k\cos\phi_k(V)
\right],
\qquad
p_{2}^{(k)}(V)
=
\frac{1}{2}
\left[
1-\mathcal{V}_k\cos\phi_k(V)
\right],
\label{eq:lcvr-port-probabilities}
\end{equation}
where $\mathcal{V}_k$ denotes the interference visibility.
The measured visibilities of the calibration interferometer were
approximately $0.999$ for both LCVRs, indicating nearly ideal
interference.

Let $N_1^{(k)}(V)$ and $N_2^{(k)}(V)$ denote the counts
recorded at Ports 1 and 2, respectively, when calibrating
LCVR $k$ at voltage $V$.
To reduce sensitivity to incident-flux fluctuations,
we used the normalized count difference
\begin{equation}
C_k(V)
=
\frac{
N_{1}^{(k)}(V)-N_{2}^{(k)}(V)
}{
N_{1}^{(k)}(V)+N_{2}^{(k)}(V)
}.
\label{eq:lcvr-normalized-difference}
\end{equation}
Ideally,
\begin{equation}
C_k(V)
=
\mathcal{V}_k\cos\phi_k(V).
\end{equation}
Because the measured interference visibility was very close to
unity, $\mathcal{V}_k\simeq0.999$, no explicit visibility
correction was applied in the experimental calibration.
Accordingly, the principal value of the phase retardance was
extracted using the unit-visibility approximation,
\begin{equation}
\phi_{k,\mathrm{raw}}(V)
=
\arccos
\left[
\frac{
N_{1}^{(k)}(V)-N_{2}^{(k)}(V)
}{
N_{1}^{(k)}(V)+N_{2}^{(k)}(V)
}
\right].
\label{eq:lcvr-phase-extraction}
\end{equation}

Because the inverse cosine returns only the principal value in
the interval $[0,\pi]$, the measured phase was subsequently
unwrapped over the voltage scan. At each voltage, the appropriate
branch
\begin{equation}
\phi_k(V)
=
\pm\phi_{k,\mathrm{raw}}(V)+2m\pi,
\qquad
m\in\mathbb{Z},
\end{equation}
was selected by requiring continuity of the retardance curve and
using the monotonic variation of the LCVR retardance with the
applied voltage. The resulting unwrapped voltage--retardance data
were fitted separately for the two devices to obtain
\begin{equation}
\phi_k
=
\mathcal{C}^{(\phi)}_k(V),
\qquad
k=1,2.
\end{equation}
The calibrated responses of LCVR$_1$ and LCVR$_2$ are shown in
Fig.~\ref{fig-lcvr_calibration}(b). The corresponding inverse
calibration functions,
\begin{equation}
V_k
=
\left[
\mathcal{C}^{(\phi)}_k
\right]^{-1}(\phi_k),
\end{equation}
were subsequently used to convert each desired phase into the
driving voltage applied to the corresponding LCVR. Since the
encoded quantum state is $2\pi$ periodic in the relative phase,
the target phase was reduced modulo $2\pi$ whenever necessary
before determining the corresponding voltage.

The phase-damping channel was implemented through classical averaging over a
sequence of randomly programmed phases. For a state with mean phase $\bar{\phi}$
and phase-damping parameter $\lambda$, the applied phases were sampled from the
Gaussian distribution
\begin{equation}
    P_{\lambda}(\phi)
    =
    \frac{1}{\sqrt{4\pi\lambda}}
    \exp\left[
    -\frac{(\phi-\bar{\phi})^2}{4\lambda}
    \right],
\label{eq:phase_distribution_experimental}
\end{equation}
which has mean $\bar{\phi}$ and variance $2\lambda$. Equivalently, the $m$th
programmed phase was generated as
\begin{equation}
    \phi_m
    =
    \bar{\phi}
    +
    \sqrt{2\lambda}\,z_m,
    \qquad
    z_m\sim\mathcal{N}(0,1).
\end{equation}
Each $\phi_m$ was reduced modulo $2\pi$ and converted into a voltage using the
independently measured inverse calibration curve of the corresponding LCVR. The
phase values were then loaded sequentially, and the coincidence counts acquired
for the individual realizations were accumulated with equal statistical weight.

For a finite sequence containing $N_{\mathrm{r}}$ random phases, this procedure
prepares the ensemble
\begin{equation}
    \rho_{N_{\mathrm{r}}}(\theta,\bar{\phi})
    =
    \frac{1}{N_{\mathrm{r}}}
    \sum_{m=1}^{N_{\mathrm{r}}}
    |\psi(\theta,\phi_m)\rangle
    \langle\psi(\theta,\phi_m)|.
\end{equation}
In the limit of a sufficiently large ensemble, it approaches
Eq.~\eqref{phsdamping}. In the experiment, we set $N_{\mathrm{r}} = 500$.
Thus, the random phase modulation leaves the populations unchanged while
reducing the magnitude of the coherence by the factor $e^{-\lambda}$.

When both encoded registers represented mixed states, random phases were sampled
independently for the two LCVRs. This independence is required to prepare the
product state
$\rho\otimes\sigma$. In particular, when measuring
$\operatorname{Tr}(\rho^2)$, the two registers were assigned the same marginal
phase distribution but independent phase realizations; applying an identical
random phase to both registers would instead generate a classically correlated
two-register ensemble.

For the phase-damping results shown in Fig.~\ref{result1}(d), we used $\lambda=0.1$,
corresponding to a phase variance of $2\lambda=0.2~\mathrm{rad}^2$ and an ideal
coherence factor
$e^{-\lambda}=e^{-0.1}\simeq0.9048$. The PSR and SOA phase shifts were
implemented by changing the mean phase $\bar{\phi}$ while keeping the variance
$2\lambda$ fixed.

{
\subsection{Acquisition times and experimental error bars}
\label{sec:experimental-acquisition}

An elementary overlap acquisition consists of recording the
coincidence counts for one programmed pair of input states and
using the four Schur-outcome probabilities to estimate
$\mathcal{O}(\rho,\sigma)=\operatorname{Tr}(\rho\sigma)$.
The four detection channels are recorded within the same
acquisition window; they do not require four sequential
integration periods. We distinguish this acquisition from a
fidelity setting, which specifies the two states whose fidelity
is to be reconstructed, and from the repeated acquisitions
used to determine an error bar.

For the pure-state QFI measurements in Figs.~\ref{result1}(a)--\ref{result1}(c), a
fidelity is equal to a single overlap. Each required overlap
was measured with a 10-s integration time on the Swabian time
tagger and was acquired 20 times. The QFI was reconstructed
for each repetition using the required fidelity settings, and
the error bars represent one standard deviation of the
resulting 20 QFI estimates. The cumulative integration time
per required pure-state fidelity setting was therefore
$20\times10=200$~s.

For the phase-damped qubits in Fig.~\ref{result1}(d), each fidelity requires
three overlap quantities, $A=\operatorname{Tr}(\rho\sigma),
B=\operatorname{Tr}(\rho^2), C=\operatorname{Tr}(\sigma^2)$ and is reconstructed
by the super-fidelity. To implement the phase-damping ensemble, 500 random phase
realizations were programmed using the LCC25 controller for
each overlap acquisition, following the procedure described
above. Each acquisition used a 250-s window to accumulate the
counts over the phase sequence. The 250~s is the duration for
the complete sequence, not the time for each of its 500
phase realizations.

Each of the three overlap quantities was acquired three times,
giving the data sets $\{A_i\}_{i=1}^{3}$,
$\{B_j\}_{j=1}^{3}$, and $\{C_k\}_{k=1}^{3}$.
All $3\times3\times3=27$ combinations were used to form
\begin{equation}
f_{ijk}=A_i+\sqrt{(1-B_j)(1-C_k)},\qquad i,j,k=1,2,3.
\label{eq:mixed-fidelity-combinations}
\end{equation}
For the respective PSR and SOA shifted-state settings, these
fidelities were converted into QFI estimates through
\begin{align}
\widehat{\mathcal{F}}^{\mathrm{PSR}}_{ijk}
&=1-f_{ijk}^{(\pi)},\\
\widehat{\mathcal{F}}^{\mathrm{SOA}}_{ijk}
&=\frac{4[1-f_{ijk}^{(\delta)}]}{\delta^2},
\end{align}
where $f_{ijk}^{(s)}$ denotes a reconstructed fidelity with a
mean-phase shift $s$, and $\delta=40^\circ$ is expressed in
radians in the SOA formula. The error bars in Fig.~\ref{result1}(d) show
the standard deviation of these 27 reconstructed QFI values
for each method. Because different combinations share the
same measured overlaps, they are not 27 independent
experimental repetitions. Their spread is reported as a
standard deviation, not as a standard error obtained by
dividing by $\sqrt{27}$.

The actual acquisition cost for one mixed-state fidelity
setting, including the data used for its error bar, is
\begin{equation}
T_{\mathrm{mixed}}
=3\ \text{overlap quantities}\times3\ \text{acquisitions}
\times250~\mathrm{s}=2250~\mathrm{s}.
\label{eq:mixed-acquisition-time}
\end{equation}
Thus, there are nine overlap acquisitions per fidelity
setting. Forming the 27 combinations is classical data
processing and adds no integration time. One set containing
one acquisition of each of the three overlaps would instead
require $3\times250=750$~s.

The closed-loop pure-state QNGD and VGD experiments used one
10-s acquisition per fidelity setting at each update.
The 20-repetition protocol for the error bars in
Figs.~\ref{result1}(a)--\ref{result1}(c) does not apply to those optimization runs.
The corresponding PSR/SOA and optimization budgets are
given in Sec.~\ref{sec:measurement-budget}.
}

\subsection{Schur measurement}
In the experiment, the Schur collective measurement employs four projectors,
specifically:
\begin{equation}
\begin{aligned}
     \hat{\Pi}_1 &= |00\rangle\langle 00|,\hat{\Pi}_2 = |\Psi^-\rangle\langle
\Psi^-|,\\
     \hat{\Pi}_3 &= |\Psi^+\rangle\langle \Psi^+|,\hat{\Pi}_4 =
|11\rangle\langle 11|,
\end{aligned}
\end{equation}
where the states $|\Psi^\pm\rangle = \frac{1}{\sqrt{2}}(|10\rangle \pm
|01\rangle)$. The combination $\hat{\Pi}_1+\hat{\Pi}_3+\hat{\Pi}_4$ serves to
project the two-qubit state into the symmetric subspace, while $\hat{\Pi}_2$
projects it into the anti-symmetric subspace. Now we consider a two-qubit
product state $\tau = \rho\otimes\sigma$ , with
\begin{equation}
    \begin{aligned}
    \rho &= a_{00}|0\rangle\langle 0|+a_{01}|0\rangle\langle
1|+a_{10}|1\rangle\langle 0|+a_{11}|1\rangle\langle 1|, \\
    \sigma &= b_{00}|0\rangle\langle 0|+b_{01}|0\rangle\langle
1|+b_{10}|1\rangle\langle 0|+b_{11}|1\rangle\langle 1|,
\end{aligned}
\end{equation}
with constraints $a_{00}+a_{11} =1$, $b_{00}+b_{11} =1$, $a_{10} = a^*_{01}$,
and $b_{10} = b^*_{01}$. The probabilities measured by the Schur collective
measurement are related to the overlap $\mathcal{O} =
\operatorname{Tr}(\rho\sigma)$, with
\begin{equation}
    \begin{aligned}
    p_1 &= \operatorname{Tr}(\tau\hat{\Pi}_1) = a_{00}b_{00},\\
    p_2 &= \operatorname{Tr}(\tau\hat{\Pi}_2)=
\frac{1}{2}(a_{00}b_{11}+a_{11}b_{00}-a_{10}b_{01}-a_{01}b_{10}),\\
    p_3 &= \operatorname{Tr}(\tau\hat{\Pi}_3)=
\frac{1}{2}(a_{00}b_{11}+a_{11}b_{00}+a_{10}b_{01}+a_{01}b_{10}),\\
    p_4 &= \operatorname{Tr}(\tau\hat{\Pi}_4)= a_{11}b_{11}.
\end{aligned}
\end{equation}

It can be shown that $p_1-p_2+p_3+p_4 =
a_{00}b_{00}+a_{01}b_{10}+a_{10}b_{01}+a_{11}b_{11}  =
\operatorname{Tr}(\rho\sigma)= \mathcal{O}$, which demonstrates that a
collective measurement on two copies of the quantum states can efficiently
determine their overlap without requiring full state tomography.

\begin{figure*}[ht]
  \centering
  \includegraphics[width=13cm]{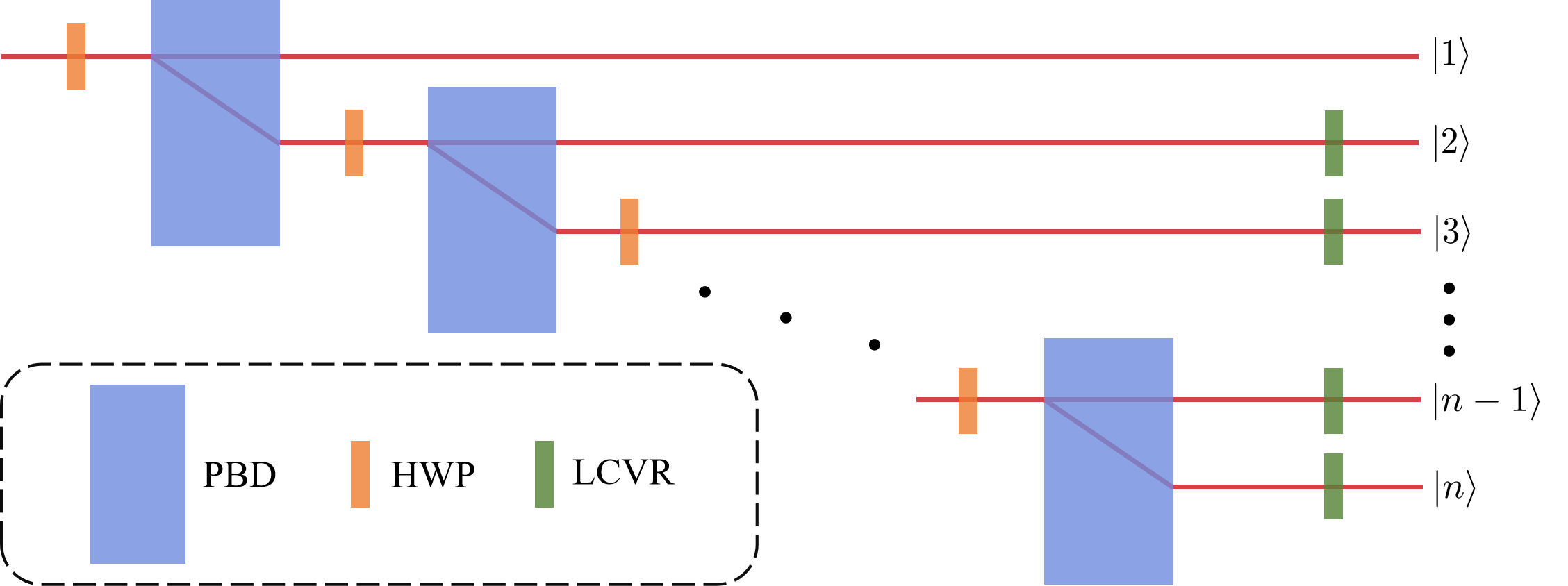}
  \caption{{Optical circuit for parameterizing an arbitrary \(n\)-dimensional
pure state in the path degree of freedom. The state is specified by \(2n-2\)
real parameters, including \(n-1\) amplitude parameters, implemented using
half-wave plates (HWPs) and polarizing beam displacers (PBDs), and \(n-1\) phase
parameters, controlled by liquid crystal variable retarders (LCVR).}}
  \label{fig:ansatz}
\end{figure*}

\section{Optical swap test fidelity measurement for
higher-dimensional states}
\label{si:F}
\label{ap5}
Experimentally preparing the arbitrary-dimensional quantum state proposed in the
main text is feasible. Here, we parameterize the $n$-dimensional quantum state
with the path DoF of photons as shown in Fig.~\ref{fig:ansatz}. Experimentally
measuring the multi-mode quantum state fidelity measurement strategy is
different from the strategy used in the text which projects the joint state on
the Schur bases. We can perform Hong-Ou-Mandel interference to realize optical
swap test and measure the fidelity.

\begin{figure}[ht]
  \centering
  \includegraphics[width=6cm]{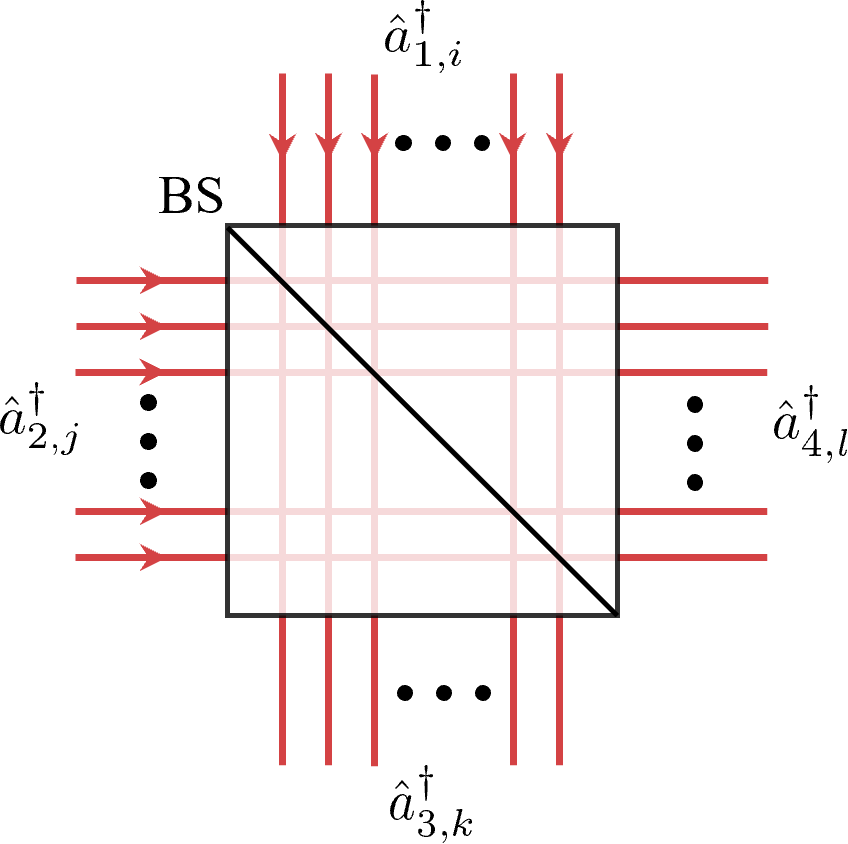}
  \caption{Realization of optical swap test with 50:50 BS. Ports 1 and 2 are
input ports and 3 and 4 are output ports.}
  \label{fig:ost}
\end{figure}

It has been shown that swap test is equivalent to the Hong-Ou-Mandel
interference, whose visibility is influenced by the indistinguishability of two
photons. It can be implemented with a balanced beam splitter (BS), as shown in
Fig.~\ref{fig:ost}. The joint state of the two input ports can be expressed with
respect to the creation operator
\begin{equation} |\psi(\boldsymbol{\theta})%
\rangle_1\otimes|\psi(\boldsymbol{\theta}^{\prime})\rangle_2=\left(\sum_{i=1}%
^{n} \alpha_{i} \hat{a}_{1, i}^{\dagger}|\mathrm{vac}\rangle\right)
\otimes\left(\sum_{j=1}^{n} \beta_{j} \hat{a}_{2,
j}^{\dagger}|\mathrm{vac}\rangle\right).
\end{equation}
Here, $\hat a_{p,i}^{\dagger}$ creates a photon in mode $i$
at port $p$, and $|\mathrm{vac}\rangle$ denotes the
multimode vacuum.
The normalized amplitudes satisfy
$\sum_i|\alpha_i|^2=\sum_i|\beta_i|^2=1$. The output state can be written as
\begin{equation}
    |\Phi\rangle_{34} = \frac{1}{2}\sum_{i,j=1}^n\alpha_i\beta_j( \hat{a}_{3,
i}^{\dagger}+ \hat{a}_{4, i}^{\dagger})( \hat{a}_{3, j}^{\dagger}- \hat{a}_{4,
j}^{\dagger})|\mathrm{vac}\rangle_3|\mathrm{vac}\rangle_{4}.
\end{equation}
Let $P_c$ denote the probability of detecting one photon
in each output port, summed over all encoded modes.
Expanding the output state gives
\begin{equation}
\begin{aligned}
    {P_c }&= \sum_{i \neq j}^{n}\left|\frac{\alpha_{i} \beta_{j}-\alpha_{j}
\beta_{i}}{2}\right|^2\\
    &=\frac{1}{2}\left( \sum_{i,j=1}^n|\alpha_i|^2|\beta_j|^2-\sum_{i=1}%
^n\alpha_i\beta_i^*\sum_{j=1}^n\alpha_j^*\beta_j \right)\\
    &=\frac{1}{2}\left( 1-\left|\langle\psi(\boldsymbol{\theta}^\prime)%
|\psi(\boldsymbol{\theta})\rangle\right|^2 \right).
\end{aligned}
\end{equation}
Therefore, the fidelity can be calculated by
\begin{equation}
    f = 1-2P_c
    \label{fidelityeq}
\end{equation}

\section{Finite-shot simulations of QFI estimation and optimization}
\label{si:G}
\label{sec:finite-shot-simulations}

In this section, we describe the finite-shot model and the
numerical procedures used to evaluate QNGD, A-QNGD, and VGD.
The simulations include the statistical uncertainty associated
with a finite number of overlap measurements, while other
experimental imperfections are not included. All finite-shot simulations concern
pure states,
for which the overlap is equal to the fidelity.

\subsection{Finite-shot fidelity estimator}
\label{sec:finite-shot-fidelity}

For each pair of parameterized states, the fidelity is evaluated
through an overlap measurement. For an exact fidelity Eq.~\eqref{fidelityeq},
the probability of detecting an antisymmetric or
coincidence event is
\begin{equation}
P_{\mathrm{c}}=\frac{1-f}{2}.
\label{eq:finite-shot-pc}
\end{equation}
For a given shifted-fidelity setting, we simulate
\(N_{\mathrm{shot}}\) independent effective two-copy
measurement trials. The number of coincidence events is sampled
according to
\begin{equation}
K\sim
\operatorname{Binomial}
\left(
N_{\mathrm{shot}},
\frac{1-f}{2}
\right),
\label{eq:finite-shot-binomial}
\end{equation}
and the corresponding finite-shot fidelity estimator is
\begin{equation}
\widehat{f}
=
1-\frac{2K}{N_{\mathrm{shot}}}.
\label{eq:finite-shot-fidelity-estimator}
\end{equation}
This estimator is unbiased and has variance
\begin{equation}
\mathbb{E}[\widehat{f}]=f,
\qquad
\operatorname{Var}(\widehat{f})
=
\frac{1-f^{2}}{N_{\mathrm{shot}}}
\leq
\frac{1}{N_{\mathrm{shot}}}.
\label{eq:finite-shot-fidelity-variance}
\end{equation}
Independent binomial samples are generated for distinct
shifted-fidelity settings. We refer to one distinct shifted-state
pair as one fidelity setting, or equivalently one fidelity
evaluation. When the same shifted setting occurs more than once
in the PSR expressions, a single sampled value is reused, while
the known self-overlap
\(f(\boldsymbol{\theta};\boldsymbol{\theta})=1\) is inserted
analytically. The estimator in
Eq.~\eqref{eq:finite-shot-fidelity-estimator} is not truncated to
the interval \([0,1]\), because such a truncation would introduce
a finite-sample bias into the reconstructed QFI matrix and
objective-function gradient.

\subsection{Random initial and target states}
\label{sec:finite-shot-random-states}

For each Hilbert-space dimension \(n\), the initial and target
states are independently sampled from a Haar-random pure-state
ensemble subject to a minimum-population constraint. Specifically,
we first generate
\begin{equation}
z_k=x_k+\mathrm{i}y_k,
\qquad
x_k,y_k\sim\mathcal{N}(0,1),
\end{equation}
and normalize the complex vector according to
\begin{equation}
c_k=\frac{z_k}{\sqrt{\sum_{j=1}^{n}|z_j|^2}}.
\end{equation}
States are accepted only when
\begin{equation}
\min_k |c_k|^2\geq 0.01.
\label{eq:min-population}
\end{equation}
The accepted state is subsequently converted into the
parameter vector of the ansatz introduced in the main text.
The condition in Eq.~\eqref{eq:min-population} avoids coordinate
singularities and extremely small QFI eigenvalues. The resulting
state ensemble is therefore a Haar-random ensemble conditioned
on the minimum-population constraint.

For every dimension, 30 independently generated initial-target
state pairs are used. Each finite-shot optimization is repeated
with three independent realizations of the binomial measurement
noise for every state pair. Consequently, each finite-shot
method is evaluated using $N_{\mathrm{traj}}=30\times3=90$ optimization
trajectories. QNGD, A-QNGD, and VGD
use exactly the same initial-target state pairs. The finite-shot
measurement outcomes are independently sampled for the different
methods because the three optimizers generally require different
sets of shifted-fidelity measurements.

\subsection{Finite-shot optimization protocol}
\label{sec:finite-shot-optimizer}

The objective function is the fidelity between the current
parameterized state and a fixed target state,
\begin{equation}
C(\boldsymbol{\theta})
=
f\left(
\boldsymbol{\theta}_{\mathrm{tar}};
\boldsymbol{\theta}
\right).
\label{eq:finite-shot-cost}
\end{equation}
The finite-shot PSR estimator of the objective-function
gradient at iteration \(t\) is denoted by
\begin{equation}
\widehat{\boldsymbol{g}}_t
=
\widehat{
\nabla_{\boldsymbol{\theta}}
C(\boldsymbol{\theta}_t)
}.
\label{eq:finite-shot-gradient}
\end{equation}

The PSRs reconstruct the QFI matrix
\(\widehat{\mathcal{F}}_t\), from which the metric used in
natural-gradient optimization is obtained as
\begin{equation}
\widehat{\mathcal{G}}_t
=
\frac{\widehat{\mathcal{F}}_t}{4}.
\label{eq:finite-shot-metric}
\end{equation}
All reported natural-gradient learning rates are defined with
respect to this metric. Regularization is applied when
constructing its inverse for the optimization update.

For QNGD, we first symmetrize the estimated metric:
\begin{equation}
\widehat{\mathcal{G}}_{t,\mathrm{s}}
=
\frac{
\widehat{\mathcal{G}}_t
+
\widehat{\mathcal{G}}_t^{\mathsf{T}}
}{2}.
\label{eq:qfi-symmetrization}
\end{equation}
Its eigendecomposition is
\begin{equation}
\widehat{\mathcal{G}}_{t,\mathrm{s}}
=
V_t\operatorname{diag}
\left(\gamma_{t,1},\ldots,\gamma_{t,2n-2}\right)
V_t^{\mathsf{T}},
\label{eq:qfi-eigendecomposition}
\end{equation}
where \(V_t\) is orthogonal and \(\gamma_{t,j}\) are the
metric eigenvalues. To stabilize inversion in the presence of
negative or very small eigenvalues, we use the
iteration-dependent floor
\begin{equation}
\epsilon_t
=
\max\!\left[
2.5\times10^{-7},
10^{-3}\max_j|\gamma_{t,j}|
\right]
\label{eq:eigenvalue-floor}
\end{equation}
and clip the eigenvalues according to
\begin{equation}
\widetilde{\gamma}_{t,j}
=
\max\!\left(\gamma_{t,j},\epsilon_t\right).
\label{eq:eigenvalue-clipping}
\end{equation}
The regularized inverse metric used in QNGD is then
\begin{equation}
\widetilde{\mathcal{G}}_t^{-1}
=
V_t\operatorname{diag}
\left(
\widetilde{\gamma}_{t,1}^{-1},
\ldots,
\widetilde{\gamma}_{t,2n-2}^{-1}
\right)
V_t^{\mathsf{T}}.
\label{eq:regularized-full-metric-inverse}
\end{equation}

For A-QNGD, only the diagonal QFI elements
\(\widehat{\mathcal{F}}_{t,jj}\) are estimated, giving the
diagonal metric entries
\(\widehat{\mathcal{G}}_{t,jj}
=\widehat{\mathcal{F}}_{t,jj}/4\).
The clipping floor is computed separately from these entries:
\[
\epsilon_{t,\mathrm{diag}}
=
\max\!\left[
2.5\times10^{-7},
10^{-3}\max_j|\widehat{\mathcal{G}}_{t,jj}|
\right].
\]
The corresponding regularized inverse diagonal metric is
\[
\widetilde{\mathcal{G}}_{t,\mathrm{diag}}^{-1}
=
\operatorname{diag}_j\!\left[
\frac{1}{
\max\!\left(
\widehat{\mathcal{G}}_{t,jj},
\epsilon_{t,\mathrm{diag}}
\right)}
\right].
\]

The search directions for the three optimization methods are
defined as
\begin{equation}
\boldsymbol{d}_t
=
\begin{cases}
\widehat{\boldsymbol{g}}_t,
& \mathrm{VGD},
\\[1mm]
\widetilde{\mathcal{G}}_{t,\mathrm{diag}}^{-1}
\widehat{\boldsymbol{g}}_t,
& \mathrm{A\mbox{-}QNGD},
\\[1mm]
\widetilde{\mathcal{G}}_t^{-1}
\widehat{\boldsymbol{g}}_t,
& \mathrm{QNGD}.
\end{cases}
\label{eq:three-optimizer-directions}
\end{equation}

Unless otherwise stated, all three methods use the common
learning rate $\eta=0.1$. In the finite-shot learning-rate
scans, $\eta$ is varied while the clipping parameters and
maximum step norm are held fixed.
To suppress excessively large parameter changes caused by
finite-shot fluctuations in nearly singular metric directions,
the actual parameter displacement is constrained by
\begin{equation}
\Delta\boldsymbol{\theta}_t
=
\begin{cases}
\eta\boldsymbol{d}_t,
&
\eta\|\boldsymbol{d}_t\|_2
\leq
\Delta_{\max},
\\[2mm]
\displaystyle
\Delta_{\max}
\frac{\boldsymbol{d}_t}
{\|\boldsymbol{d}_t\|_2},
&
\eta\|\boldsymbol{d}_t\|_2
>
\Delta_{\max},
\end{cases}
\qquad
\Delta_{\max}=0.30.
\label{eq:step-norm-cap}
\end{equation}
The parameters are subsequently updated according to
\begin{equation}
\boldsymbol{\theta}_{t+1}
=
\boldsymbol{\theta}_t
+
\Delta\boldsymbol{\theta}_t,
\label{eq:finite-shot-update}
\end{equation}
after which every parameter is wrapped modulo \(2\pi\).

For visualization, the fidelity at each stored iterate is
evaluated exactly from the simulated state:
\begin{equation}
f_t
=
f\left(
\boldsymbol{\theta}_{\mathrm{tar}};
\boldsymbol{\theta}_t
\right).
\label{eq:exact-diagnostic-fidelity}
\end{equation}
No additional sampling noise is introduced into this plotted
quantity. The exact fidelity is used for numerical diagnostics
and to determine first-passage iterations; in simulations run
until a target fidelity is reached, it also provides the
stopping criterion. Consequently, the
convergence curves directly reflect the effect of finite-shot
QFI and gradient estimation on the optimization dynamics.

For trajectory \(r\), the first-passage iteration to a fidelity
threshold \(f_*\) is defined as
\begin{equation}
T_{f_*}^{(r)}
=
\min\left\{
t:
f_t^{(r)}\geq f_*
\right\}.
\label{eq:common-first-passage}
\end{equation}
Unless otherwise stated, ensemble statistics are reported using
the median \(Q_{50}\) and the interquartile interval
\([Q_{25},Q_{75}]\).

\subsection{Category-resolved finite-shot QFI error for \texorpdfstring{\(n=3\)}{n=3}}
\label{sec:n3-category-error}

For \(n=3\), the parameter vector is ordered as
\begin{equation}
\boldsymbol{\theta}
=
(\theta_1,\theta_2,\phi_1,\phi_2)^{\mathsf{T}},
\end{equation}
and the two perturbation sets are
\begin{equation}
\mathcal{S}_1
=
\{
\delta_{\theta_1},
\delta_{\phi_1},
\delta_{\phi_2}
\},
\qquad
\mathcal{S}_2
=
\{
\delta_{\theta_2}
\}.
\end{equation}
The ten distinct upper-triangular QFI entries therefore consist of six
category-1 elements, one category-2 element, and three
category-3 elements:
\begin{align}
\text{Category 1:}\quad&
\mathcal{F}_{\theta_1\theta_1},
\mathcal{F}_{\theta_1\phi_1},
\mathcal{F}_{\theta_1\phi_2},
\mathcal{F}_{\phi_1\phi_1},
\mathcal{F}_{\phi_1\phi_2},
\mathcal{F}_{\phi_2\phi_2},
\\
\text{Category 2:}\quad&
\mathcal{F}_{\theta_2\theta_2},
\\
\text{Category 3:}\quad&
\mathcal{F}_{\theta_1\theta_2},
\mathcal{F}_{\theta_2\phi_1},
\mathcal{F}_{\theta_2\phi_2}.
\end{align}
After reusing identical shifts and inserting the self-overlap
analytically, the category-1, category-2, and category-3
contributions require 15, 3, and 24 nontrivial settings,
respectively. Thus, the complete \(4\times4\) QFI matrix requires
42 nontrivial settings for \(n=3\).

An individual QFI element can be written as
\begin{equation}
\widehat{\mathcal{F}}_{\mu\nu}
=
c_0+
\sum_s c_s\widehat{f}_s.
\label{eq:qfi-linear-estimator}
\end{equation}
For a fixed parameter vector, independent measurements of distinct
settings give
\begin{equation}
\begin{aligned}
\operatorname{Var}\!\left(\widehat{\mathcal F}_{\mu\nu}\right)
&=\sum_s c_s^2\operatorname{Var}(\widehat f_s)\\
&=\frac{1}{N_{\mathrm{shot}}}\sum_s c_s^2(1-f_s^2)\\
&\leq\frac{\sum_s c_s^2}{N_{\mathrm{shot}}}.
\end{aligned}
\label{eq:qfi-error-propagation}
\end{equation}
Here, $s$ indexes distinct measured settings, with coefficients
of identical shifts combined before applying the variance formula.
The known self-overlap contributes only to $c_0$ and has no
sampling variance.
The squared coefficient norms are
\begin{equation}
\sum_s c_s^2
=
1,\ 9,\ 3
\end{equation}
for categories 1, 2, and 3, respectively. The resulting
worst-case standard-deviation bounds are
\begin{equation}
\sigma_1
\leq
\frac{1}{\sqrt{N_{\mathrm{shot}}}},
\qquad
\sigma_2
\leq
\frac{3}{\sqrt{N_{\mathrm{shot}}}},
\qquad
\sigma_3
\leq
\sqrt{\frac{3}{N_{\mathrm{shot}}}}.
\label{eq:category-error-bounds}
\end{equation}
The category-specific setting counts and error bounds are
summarized in Table~\ref{tab:n3-category-errors}.

\begin{table*}[t]
\caption{
Finite-shot QFI structure for \(n=3\). The number of distinct
settings accounts for reuse of identical shifted fidelities and
excludes the analytically known self-overlap.
}
\label{tab:n3-category-errors}
\begin{ruledtabular}
\begin{tabular}{c|c|c|c|c}
Category
&
Distinct QFI entries
&
PSR terms per element
&
Distinct settings
&
Worst-case standard-deviation bound
\\
\hline
1
&
6
&
4
&
15
&
\(N_{\mathrm{shot}}^{-1/2}\)
\\
2
&
1
&
16
&
3
&
\(3N_{\mathrm{shot}}^{-1/2}\)
\\
3
&
3
&
8
&
24
&
\(\sqrt{3}N_{\mathrm{shot}}^{-1/2}\)
\end{tabular}
\end{ruledtabular}
\end{table*}

The state-independent bounds in Table~\ref{tab:n3-category-errors}
summarize the worst-case sensitivity. The theoretical curves below
use the actual shifted fidelities of a fixed parameter ensemble.

To quantify the category-resolved QFI error, we draw
$N_{\mathrm{par}}=100$ independent $n=3$ parameter vectors
satisfying Eq.~\eqref{eq:min-population} and keep them fixed
throughout the analysis. Each Monte Carlo batch contains
$N_{\mathrm{rep}}=200$ newly generated finite-shot QFI estimates
per parameter vector at each shot number
$N_{\mathrm{shot}}=100,1000,10000$.
We repeat this calculation in 50 independent batches, using the
same 100 parameter vectors in every batch and at every shot number.
This analysis uses the unregularized full QFI estimator, before
conversion to the optimization metric or eigenvalue regularization.
The exact reference QFI is calculated by
Eq.~\eqref{eq:exact-pure-state-qfi-reference}. For category $c$, containing
$N_c$ distinct upper-triangular
entries, the pooled RMSE is calculated separately for each batch as
\begin{equation}
\operatorname{RMSE}_c
=
{\left[
  \frac{1}{N_{\mathrm{par}}N_{\mathrm{rep}}N_c}
  \sum_{p=1}^{N_{\mathrm{par}}}
  \sum_{r=1}^{N_{\mathrm{rep}}}
  \sum_{(\mu,\nu)\in c}
  \bigl(
    \widehat{\mathcal{F}}_{\mu\nu}^{(p,r)}
    - \mathcal{F}_{\mu\nu}^{(p)}
  \bigr)^2
\right]^{1/2}}.
\label{eq:category-rmse}
\end{equation}
Markers show the mean of the 50 batch RMSEs, and error bars
indicate one sample standard deviation across batches.
These error bars describe the variability of the pooled RMSE
for the fixed parameter ensemble.

\begin{figure}[t]
\centering
\includegraphics[width=9cm]{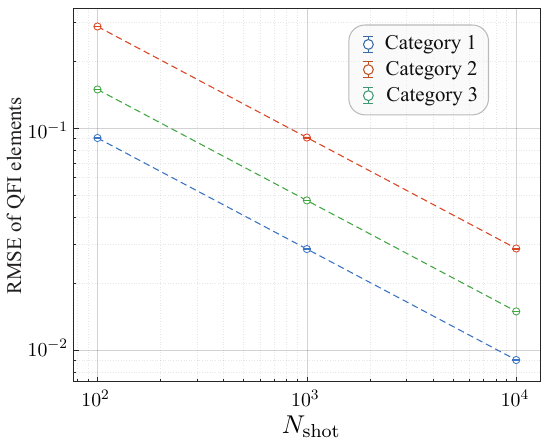}
\caption{
Category-resolved finite-shot QFI errors for $n=3$.
Markers show the mean pooled RMSE over 50 independent Monte
Carlo batches, and error bars indicate one sample standard
deviation across batches. Every batch uses the same 100 parameter
vectors and 200 generated finite-shot realizations per
parameter vector at each shot number
$N_{\mathrm{shot}}=100,1000,10000$.
Dashed lines are calculated using the equality in
Eq.~\eqref{eq:qfi-error-propagation} with the exact shifted
fidelities of the same fixed parameter vectors. For each category,
the variances are averaged over the parameter vectors and QFI
entries before taking the square root. Both axes are logarithmic.
}
\label{fig:si-n3-qfi-rmse}
\end{figure}

The dashed lines in Fig.~\ref{fig:si-n3-qfi-rmse} are calculated
using the equality in Eq.~\eqref{eq:qfi-error-propagation}, with
the exact shifted fidelities of the same 100 fixed parameter
vectors. For each category, the theoretical variances are averaged
over these parameter vectors and the QFI entries in that category,
and the square root is taken for comparison with the pooled RMSE.
For unbiased PSR estimates, this gives the square root of the
expected pooled mean-square error. The resulting theoretical
values are deterministic for the fixed ensemble at each shot number.

The Monte Carlo results agree with these theoretical curves and
follow the expected $N_{\mathrm{shot}}^{-1/2}$ scaling.
For the fixed ensemble considered here, category 2 has the largest
error, followed by categories 3 and 1, consistent with the variances
calculated from the PSR coefficients and the actual shifted fidelities.

\subsection{Dependence of the optimization on the shot number for \texorpdfstring{\(n=3\)}{n=3}}
\label{sec:n3-shot-dependence}

To illustrate the effect of finite sampling on the optimization
dynamics, we perform an additional \(n=3\) analysis using
$N_{\mathrm{shot}}=100, 1000, 10000$ two-copy trials. The common
state-pair ensemble and finite-shot repetitions described in
Sec.~\ref{sec:finite-shot-random-states} are used for all three
shot numbers and optimization methods.

For comparison, noiseless QNGD is evaluated using exact
fidelity values in both the QFI and gradient PSRs. The
\(N_{\mathrm{shot}}=1000\)
finite-shot trajectories are identical to the \(n=3\) data used
in the main-text comparison.

\begin{figure*}[t]
\centering
\includegraphics[width=0.9\textwidth]
{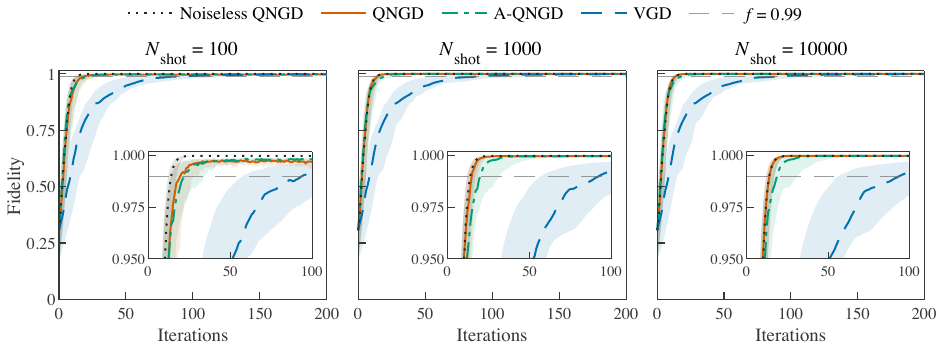}
\caption{
Finite-shot optimizer comparison for \(n=3\). The left, center,
and right panels correspond to
\(N_{\mathrm{shot}}=100\), \(1000\), and \(10000\) effective
two-copy trials per shifted-fidelity setting, respectively.
Each panel compares noiseless QNGD with finite-shot QNGD,
A-QNGD, and VGD. For QNGD, both the complete QFI matrix and
the objective gradient are estimated from finite-shot PSRs.
A-QNGD uses the finite-shot diagonal QFI and gradient, whereas
VGD uses only the finite-shot gradient. Curves denote pointwise
ensemble medians and shaded regions denote pointwise
interquartile intervals. The same initial-target state pairs,
learning rate, QFI regularization, and maximum step norm are
used in all panels. The main panels show iterations
\(0\)--\(200\), and the insets show iterations \(0\)--\(100\)
on an expanded fidelity scale from \(0.950\) to \(1.002\).
}
\label{fig:si-n3-shot-comparison}
\end{figure*}

For a fixed iteration \(t\), let
\(\{f_t^{(r)}\}_{r=1}^{N_{\mathrm{traj}}}\) denote the ensemble
of fidelity values. The solid or patterned curves in
Fig.~\ref{fig:si-n3-shot-comparison} show the pointwise median
\begin{equation}
\widetilde{f}(t)
=
Q_{50}
\left(
\{f_t^{(r)}\}
\right),
\end{equation}
whereas the shaded regions show the pointwise interquartile
interval
\begin{equation}
\left[
Q_{25}
\left(
\{f_t^{(r)}\}
\right),
Q_{75}
\left(
\{f_t^{(r)}\}
\right)
\right].
\label{eq:pointwise-iqr}
\end{equation}
The shaded regions therefore describe the central 50\% of the
trajectory distribution and are not confidence intervals for
the median. For the finite-shot methods, this distribution
contains both the variation among different optimization tasks
and the variation among independent shot-noise realizations.

As shown in Fig.~\ref{fig:si-n3-shot-comparison}, the statistical
dispersion is most pronounced at \(N_{\mathrm{shot}}=100\).
Increasing the number of shots reduces the width of the
interquartile regions and brings the finite-shot QNGD trajectory
progressively closer to the noiseless reference.
Fig.~\ref{fig:si-n3-shot-comparison} displays 200 updates for visual clarity.

\section{Learning-rate dependence}
\label{si:H}
\label{sec:learning-rate-dependence}

We examine whether the convergence comparisons in the main text
depend on the particular learning rates used in the qubit
experiment and in the higher-dimensional finite-shot
simulations. Convergence is quantified using the first-passage
iteration defined in Eq.~\eqref{eq:common-first-passage}.

\subsection{Analysis of the learning-rate effect in the qubit case}
\label{sec:qubit-learning-rate}

We use the metric convention
\(\mathcal G=\mathcal F/4\) defined in
Eq.~\eqref{eq:finite-shot-metric}. Accordingly, all reported
natural-gradient learning rates denote the coefficient
multiplying \(\mathcal G^{-1}\nabla f\).
For the qubit analysis, we use the same initial and target
parameters as in the experiment,
\[
(\theta_i,\phi_i)
=
\left(
\frac{7\pi}{9},\frac{\pi}{3}
\right),
\qquad
(\theta_0,\phi_0)
=
\left(
\frac{\pi}{3},\frac{\pi}{6}
\right),
\]
and set the first-passage threshold to the experimentally
achieved fidelity \(f_*=0.9964\).

\begin{figure*}[t]
\centering
\includegraphics[width=0.92\textwidth]
{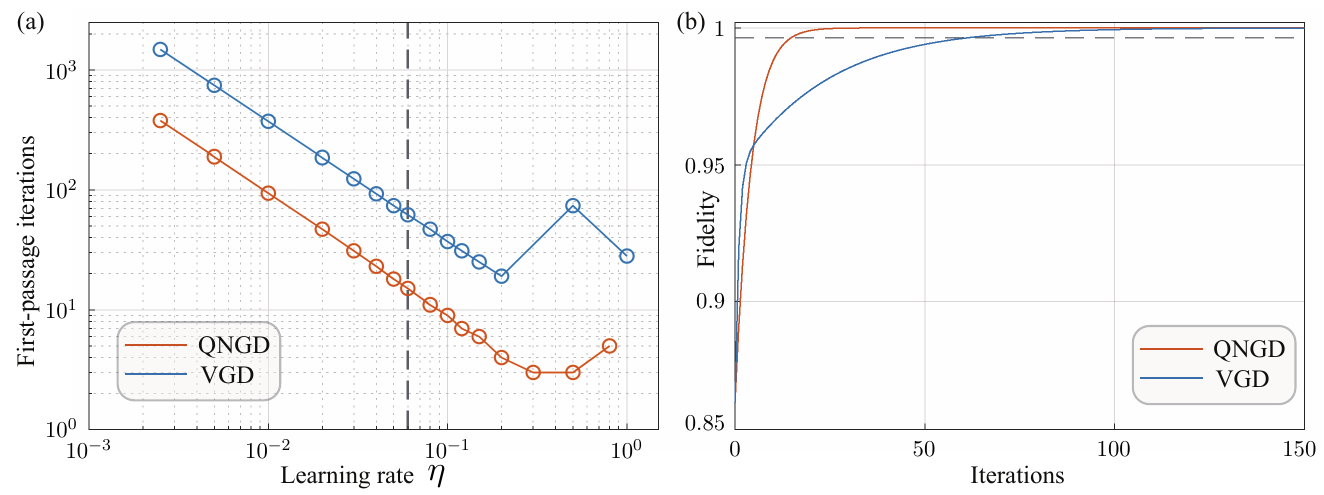}
\caption{
Learning-rate dependence for the experimental qubit instance.
The panel (a) shows the first-passage iterations required by
QNGD and VGD to reach \(f\geq0.9964\). The horizontal
and vertical axes are logarithmic. The panel (b) shows
the corresponding noiseless trajectories at \(\eta=0.06\).
The vertical dashed line in the left panel marks the learning
rate \(\eta=0.06\) used in the experiment.
}
\label{fig:qubit-learning-rate}
\end{figure*}

Figure~\ref{fig:qubit-learning-rate} shows the noiseless
learning-rate dependence. At the experimentally used value
\(\eta=0.06\), QNGD reaches the threshold in 15 iterations,
whereas VGD requires 62 iterations. The noiseless simulations are used to assess
the robustness of the convergence ordering with respect to variations in the
learning rate. Experimental noise perturbs the optimization trajectories,
leading to convergence after 34 iterations for QNGD and 102 iterations for VGD.
Nevertheless, the simulated and experimental trajectories exhibit similar
overall convergence trends, indicating that the noiseless model captures the
essential relative convergence behavior of the two algorithms. More generally,
QNGD
requires fewer first-passage iterations than VGD at every
tested learning rate in the common range
\(0.0025\leq\eta\leq0.20\). Thus, the convergence ordering
observed at \(\eta=0.06\) is not associated with an isolated
choice of the learning rate.

\subsection{Finite-shot learning-rate dependence for
\texorpdfstring{\(n=3,6,9\)}{n=3,6,9}}
\label{sec:n369-learning-rate}

For each dimension and learning rate, QNGD, A-QNGD, and VGD
are evaluated using the common state-pair ensemble and
finite-shot optimization protocol defined in
Secs.~\ref{sec:finite-shot-random-states} and
\ref{sec:finite-shot-optimizer}. Every shifted-fidelity setting
uses \(N_{\mathrm{shot}}=1000\) effective two-copy trials.

\begin{figure*}[t]
\centering
\includegraphics[width=0.9\textwidth]
{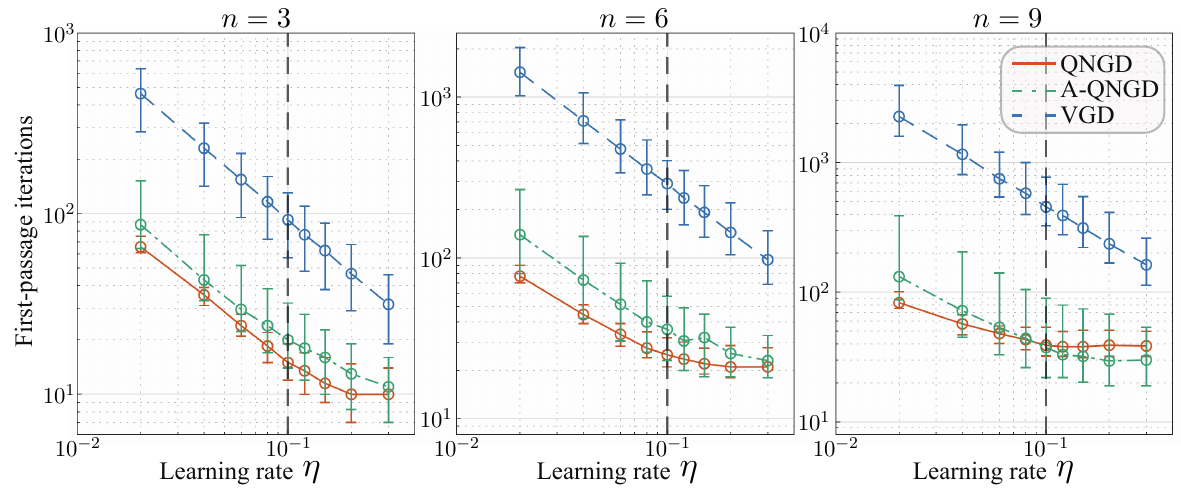}
\caption{
Finite-shot learning-rate dependence for \(n=3\) (left),
\(n=6\) (center), and \(n=9\) (right). Each point shows the
median first-passage iteration required to reach
\(f\geq0.99\), and the error bars show the interquartile
interval over 90 trajectories. Each shifted-fidelity setting
uses \(N_{\mathrm{shot}}=1000\) effective two-copy trials. The vertical dashed
line marks
the common learning rate \(\eta=0.1\) used in the main-text
comparison.
}
\label{fig:n369-learning-rate}
\end{figure*}

We scan
\[
\eta\in
\{0.02,0.04,0.06,0.08,0.10,0.12,0.15,0.20,0.30\}
\]
and use \(f_*=0.99\) as the first-passage threshold.
Figure~\ref{fig:n369-learning-rate} shows the median
first-passage iteration, with error bars indicating the
interquartile interval \([Q_{25},Q_{75}]\). All 90 trajectories reached the
threshold for every dimension,
method, and scanned learning rate.

At the common learning rate \(\eta=0.1\), the first-passage
results and corresponding measurement budgets are listed in
Table~\ref{tab:first-passage-budget}. QNGD has the smaller
median first-passage count for \(n=3\) and \(n=6\).
For \(n=9\), A-QNGD yields a slightly smaller median,
\(37.5\), compared with \(39\) for QNGD, but its interquartile
interval, \([22,89.75]\), is substantially broader than
the QNGD interval, \([32.25,53.75]\).

The full learning-rate scan places this \(n=9\) comparison
in a broader context. QNGD has the smaller median first-passage
count at the tested learning rates from \(\eta=0.02\) to
\(0.08\), whereas A-QNGD has the smaller median from
\(\eta=0.10\) to \(0.30\). Thus, the relative median performance
depends on the learning rate, and the crossover at
\(\eta=0.1\) is not an isolated observation. Across the scan,
however, the interquartile intervals overlap substantially,
and A-QNGD exhibits greater trajectory-to-trajectory variability
over much of the range. Taken together, these results suggest
comparable convergence performance for the two natural-gradient
methods in this regime, with both remaining substantially
faster than VGD.

An interpretation is that the diagonal approximation
introduces a bias--variance trade-off under finite sampling.
Discarding the off-diagonal QFI estimates removes potentially
useful geometric correlations, but it also avoids inverting
finite-shot fluctuations in those matrix elements. In addition,
the maximum-step constraint is activated more frequently for the
full-QFI update in the moderate-to-large learning-rate regime,
which reduces its sensitivity to further increases in \(\eta\).
The observed crossover should therefore not be interpreted as
evidence that the diagonal metric is intrinsically superior to
the complete QFI metric. Rather, it reflects the combined
effects of finite sampling, metric regularization, and the
imposed step-size constraint for the tested instances.

Overall, both QNGD and A-QNGD require fewer median
first-passage iterations than VGD at every tested learning rate
in the range $0.02\leq\eta\leq0.30$
for all three dimensions. The iteration-count advantage
reported in the main text is therefore not specific to the
single common choice \(\eta=0.1\).

\section{Measurement-budget analysis}
\label{si:I}
\label{sec:measurement-budget}

{
We first report the acquisition-time budgets
for the PSR/SOA QFI measurements in Fig.~\ref{result1} and then compare
the experimental QNGD/VGD budgets at their common achieved
fidelity $f\simeq0.9964$. For the higher-dimensional
simulations, we compare QNGD, A-QNGD, and VGD at the common
threshold $f_*=0.99$. The high-dimensional
analysis uses the state-pair ensemble, finite-shot convention,
and setting-reuse rule defined in
Sec.~\ref{sec:finite-shot-simulations}. Its statistics are
based on the same 90 trajectories per method and dimension.
}

\subsection{Acquisition budgets for the PSR--SOA comparison}
\label{sec:psr-soa-budget}

The budgets below are the acquisition times implied by the
reconstruction formulas at fixed state parameters, including
the repeated acquisitions used for the error bars in Fig.~\ref{result1}.
Under the protocols described in
Sec.~\ref{sec:experimental-acquisition}, each pure-state
fidelity setting requires $20\times10=200$~s. Each mixed-state
fidelity setting requires three overlap quantities, each
acquired three times for 250~s, giving $3\times3\times250=2250$~s.

For either pure-state diagonal QFI element, PSR and SOA each
require one shifted fidelity setting and hence 200~s.
A standalone reconstruction of $\mathcal{F}_{\theta\phi}$
requires four PSR settings or three SOA settings, corresponding
to 800~s and 600~s, respectively. For a full pure-state QFI
matrix, reuse of the diagonal settings gives six PSR settings
and three SOA settings, or 1200~s and 600~s. Analytically known
self-overlaps are excluded from these counts. For the
mixed-state phase-QFI element, both methods require one
fidelity setting and therefore 2250~s.

Thus, the PSR/SOA comparisons use the same acquisition
protocol per overlap, but their total integration times are
not matched for the pure-state off-diagonal element or the
full matrix. The results characterize QFI-estimation accuracy
under these stated acquisition conditions. The cumulative
budget for completing qubit optimization is evaluated
separately in next subsection.

\subsection{Cumulative integration time for qubit optimization}
\label{sec:qubit-optimization-budget}

In the reported qubit experiment, QNGD reaches the same fidelity of
$f\simeq0.9964$ as VGD with approximately
26.7\% less cumulative integration time. This reduction
results from the smaller number of updates required by
QNGD, which compensates for its additional QFI-measurement
cost per update.

Each QNGD update requires six fidelity evaluations for the
QFI matrix and four for the objective-function gradient,
whereas each VGD update requires only the four fidelity
evaluations used to estimate that gradient.
Both methods additionally use one unshifted-fidelity
measurement after each update to monitor the trajectory.
Each fidelity evaluation uses a single 10-s acquisition;
the 20-repetition protocol used for the static QFI error
bars in Fig.~\ref{result1} is not applied during optimization.
The per-update integration times, including monitoring,
are therefore 110~s for QNGD and 50~s for VGD.

To reach the common fidelity, QNGD requires 34 updates and
VGD requires 102 updates. Including all QFI, gradient,
and subsequent monitoring measurements through this point,
the total numbers of fidelity evaluations are
\begin{align}
N_{\mathrm{QNGD}}&=34(6+4+1)=374,\\
N_{\mathrm{VGD}}&=102(4+1)=510.
\end{align}
The corresponding cumulative integration times are
\begin{align}
T_{\mathrm{QNGD}}&=374\times10~\mathrm{s}
=3740~\mathrm{s}\simeq62.3~\mathrm{min},\\
T_{\mathrm{VGD}}&=510\times10~\mathrm{s}
=5100~\mathrm{s}=85~\mathrm{min}.
\end{align}
Thus, although each QNGD update costs 2.2 times as much
integration time, it requires only one third as many
updates, reducing the cumulative integration time by
approximately 26.7\%. These totals cover the update and
monitoring acquisitions and exclude initial-point
characterization and calibration. The reduction applies
to this qubit experiment; measurement-budget scaling in
higher-dimensional simulations is examined separately below.

\subsection{Measurement budget per update for higher-dimensional states}
\label{sec:budget-per-update}

After reusing identical settings, the numbers of fidelity
evaluations required for each parameter update are
\begin{align}
M_{\mathrm{QNGD}}
&=
18n^2-48n+34,
\\
M_{\mathrm{A\text{-}QNGD}}
&=
10n-14,
\\
M_{\mathrm{VGD}}
&=
6n-8.
\label{eq:fidelity-evaluations-per-update}
\end{align}
For QNGD, this count includes the complete QFI matrix and the
objective-function gradient. For A-QNGD, it includes the
diagonal QFI and the gradient, whereas VGD requires only the
gradient.

Because every fidelity setting is sampled
\(N_{\mathrm{shot}}=1000\) times, an optimizer requiring
\(M\) fidelity evaluations for each update uses \(1000M\) effective two-copy
trials. A generic two-copy measurement requires two logical state copies per
trial and therefore \(2000M\) logical state copies per update. The corresponding
budgets are listed in Table~\ref{tab:budget-per-update}.

\begin{table*}[t]
\caption{
Measurement budget per parameter update. One fidelity
evaluation corresponds to one distinct shifted-fidelity
setting, and each setting is sampled using
\(N_{\mathrm{shot}}=1000\) effective two-copy trials.
}
\label{tab:budget-per-update}
\begin{ruledtabular}
\begin{tabular}{c l r r r}
\(n\)
&
Method
&
\begin{tabular}{c}
Fidelity evaluations\\
per update
\end{tabular}
&
\begin{tabular}{c}
Two-copy trials\\
per update
\end{tabular}
&
\begin{tabular}{c}
Logical state copies\\
per update
\end{tabular}
\\
\hline
3 & QNGD   & 52   & \(5.20\times10^{4}\) & \(1.04\times10^{5}\) \\
3 & A-QNGD & 16   & \(1.60\times10^{4}\) & \(3.20\times10^{4}\) \\
3 & VGD    & 10   & \(1.00\times10^{4}\) & \(2.00\times10^{4}\) \\
\hline
6 & QNGD   & 394  & \(3.94\times10^{5}\) & \(7.88\times10^{5}\) \\
6 & A-QNGD & 46   & \(4.60\times10^{4}\) & \(9.20\times10^{4}\) \\
6 & VGD    & 28   & \(2.80\times10^{4}\) & \(5.60\times10^{4}\) \\
\hline
9 & QNGD   & 1060 & \(1.06\times10^{6}\) & \(2.12\times10^{6}\) \\
9 & A-QNGD & 76   & \(7.60\times10^{4}\) & \(1.52\times10^{5}\) \\
9 & VGD    & 46   & \(4.60\times10^{4}\) & \(9.20\times10^{4}\)
\end{tabular}
\end{ruledtabular}
\end{table*}

\subsection{Budget required to reach the target fidelity}
\label{sec:first-passage-budget}

Using the first-passage definition in
Eq.~\eqref{eq:common-first-passage}, we write
\(T_r\equiv T_{0.99}^{(r)}\) for the common threshold used in
this section. If method \(a\) requires \(M_a\) fidelity
evaluations per update, the total number of fidelity evaluations
required by trajectory \(r\) is \(T_rM_a\). The corresponding
numbers of effective two-copy trials and logical state copies
are \(1000T_rM_a\) and \(2000T_rM_a\), respectively.

Table~\ref{tab:first-passage-budget} reports the first-passage
results using the median and interquartile notation defined in
Sec.~\ref{sec:finite-shot-optimizer}. The last two columns give
the corresponding median numbers of effective two-copy trials
and logical state copies.

\begin{table*}[t]
\caption{
First-passage measurement budgets required to reach
\(f\geq0.99\). The iteration and fidelity-evaluation columns
show the median and interquartile interval over all 90
trajectories.
}
\label{tab:first-passage-budget}
\begin{ruledtabular}
\begin{tabular}{c l c c r r}
\(n\)
&
Method
&
\begin{tabular}{c}
Iterations to \(f\geq0.99\)\\
\(Q_{50}[Q_{25},Q_{75}]\)
\end{tabular}
&
\begin{tabular}{c}
Total fidelity evaluations\\
\(Q_{50}[Q_{25},Q_{75}]\)
\end{tabular}
&
\begin{tabular}{c}
Median two-copy\\
trials
\end{tabular}
&
\begin{tabular}{c}
Median logical\\
state copies
\end{tabular}
\\
\hline
3 & QNGD
& \(15[12,19]\)
& \(780[624,988]\)
& \(7.80\times10^{5}\)
& \(1.56\times10^{6}\)
\\
3 & A-QNGD
& \(20[14,32]\)
& \(320[224,512]\)
& \(3.20\times10^{5}\)
& \(6.40\times10^{5}\)
\\
3 & VGD
& \(92.5[57,130.25]\)
& \(925[570,1302.5]\)
& \(9.25\times10^{5}\)
& \(1.85\times10^{6}\)
\\
\hline
6 & QNGD
& \(25[21,32]\)
& \(9850[8274,12608]\)
& \(9.85\times10^{6}\)
& \(1.97\times10^{7}\)
\\
6 & A-QNGD
& \(36[23,57.75]\)
& \(1656[1058,2656.5]\)
& \(1.656\times10^{6}\)
& \(3.312\times10^{6}\)
\\
6 & VGD
& \(290[200.75,402.25]\)
& \(8120[5621,11263]\)
& \(8.120\times10^{6}\)
& \(1.624\times10^{7}\)
\\
\hline
9 & QNGD
& \(39[32.25,53.75]\)
& \(41340[34185,56975]\)
& \(4.134\times10^{7}\)
& \(8.268\times10^{7}\)
\\
9 & A-QNGD
& \(37.5[22,89.75]\)
& \(2850[1672,6821]\)
& \(2.850\times10^{6}\)
& \(5.700\times10^{6}\)
\\
9 & VGD
& \(455.5[326.25,774]\)
& \(20953[15007.5,35604]\)
& \(2.0953\times10^{7}\)
& \(4.1906\times10^{7}\)
\end{tabular}
\end{ruledtabular}
\end{table*}

Both natural-gradient methods require substantially fewer
iterations than VGD for all three dimensions. QNGD has the
smallest median first-passage iteration count for \(n=3\) and
\(n=6\), whereas A-QNGD has a slightly smaller median count
than QNGD for \(n=9\).

The complete QFI estimation in QNGD introduces a quadratic
per-update measurement overhead. For \(n=3\), the reduction in
iteration count is sufficient to compensate for this overhead,
and the median total fidelity-evaluation budget of QNGD is
approximately \(15.7\%\) lower than that of VGD. For \(n=6\)
and \(n=9\), however, the median QNGD budget is approximately
\(21.3\%\) and \(97.3\%\) higher than the corresponding VGD
budget, respectively.

A-QNGD provides the lowest median total fidelity-evaluation
budget for all three dimensions. Relative to VGD, its median
budget is reduced by approximately \(65.4\%\), \(79.6\%\), and
\(86.4\%\) for \(n=3\), \(n=6\), and \(n=9\), respectively.

These results distinguish the iteration-count advantage from
the total measurement budget. QNGD substantially accelerates
the optimization, but its full-metric measurement overhead
becomes increasingly important as the dimension increases.
A-QNGD retains most of the convergence improvement while
providing the most favorable measurement-budget trade-off for
the tested dimensions.

\section{Error analysis}
\label{si:J}
\subsection{Root mean square error calculation}
We quantify the agreement between the measured pure-state
QFI elements and their theoretical values using the
root-mean-square error (RMSE),
\begin{equation}
    \text{RMSE} = \sqrt{ \frac{1}{\mathcal{N}} \sum_{i=1}^{\mathcal{N}} (E_i -
T_i)^2 },
\end{equation}
where $\mathcal{N}$ represents the total number of experimental data points.
Here, $E_i$ is the mean of the experimentally reconstructed QFIM
elements at point $i$, and $T_i$ is the corresponding
exact theoretical value. For the PSRs approach, the error is
$\text{RMSE}_{P}=0.089$. In contrast, the SOA approach exhibits significantly
larger errors of $\text{RMSE}_{10^\circ}=1.657$ and
$\text{RMSE}_{20^\circ}=1.648$ for the different perturbation settings.
\label{ap6}

In the following subsections, we analyze the approximation error intrinsic to
the SOA method, as well as the experimental error associated with the SOA-based
measurement of $\mathcal{F}_{\theta\theta}$.
\begin{figure}[ht]
  \centering
  \includegraphics[width=8.5cm]{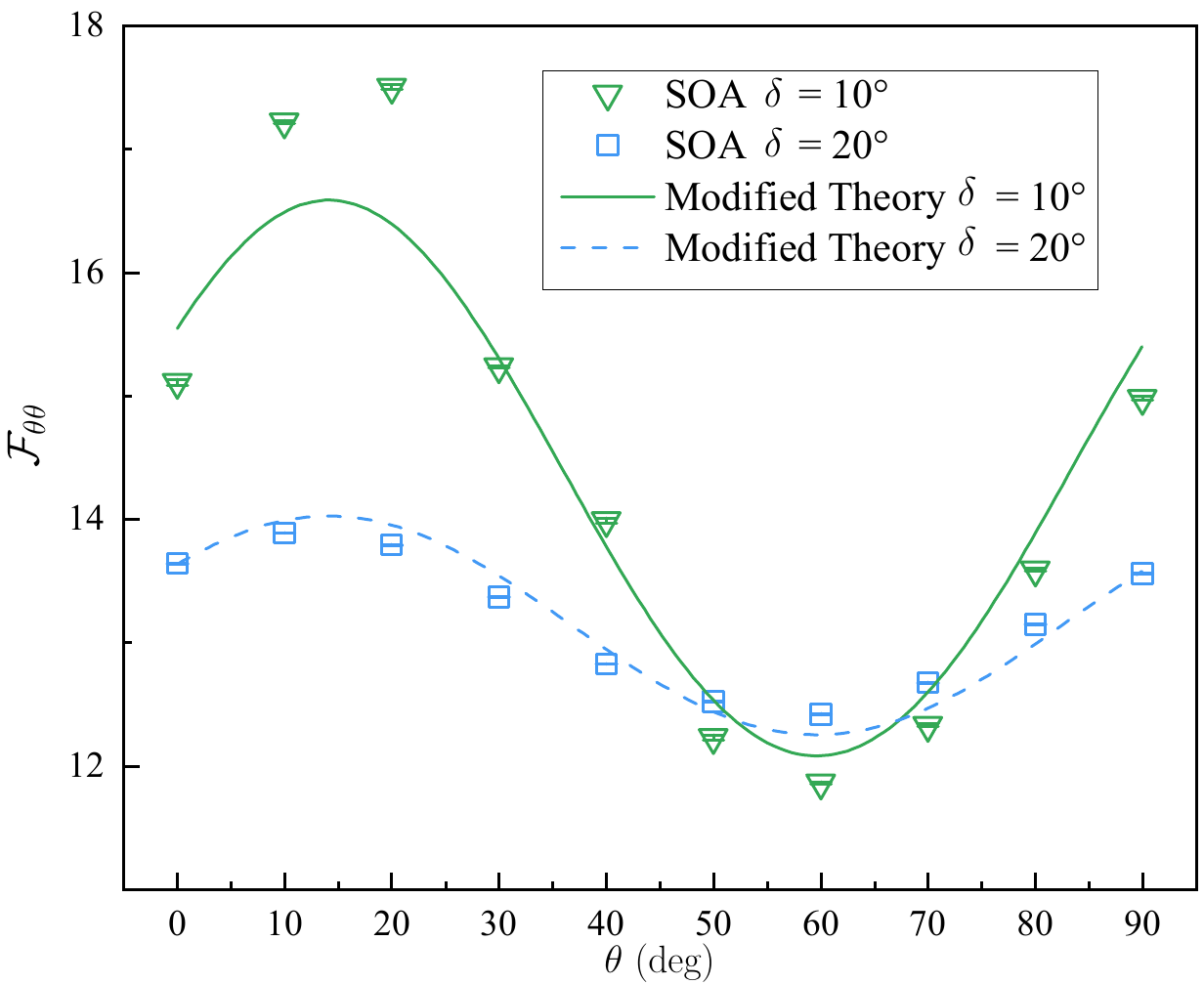}
  \caption{Error analysis of the optical setup. The modified theory lines are
based on the modeled wave-plates' imperfection $\delta_{err}(\theta)$, where the
maximum of the imperfection is about $1.17^\circ$.}
  \label{Error}
\end{figure}

\subsection{SOA approximation error}
{For the pure-state qubit
$|\psi(\theta,\phi)\rangle
=\cos(2\theta)|H\rangle
+e^{i\phi}\sin(2\theta)|V\rangle$,
which is the state family used for the
$\mathcal{F}_{\theta\theta}$ measurements in Fig.~\ref{result1}(b), the
intrinsic SOA approximation error associated with a perturbation
$\delta$ in $\theta$ is}
\begin{equation}
\begin{aligned}
\Delta_{\theta}^{\mathrm{appr}}
&=
\mathcal{F}_{\theta\theta}^{\mathrm{appr}}
-
\mathcal{F}_{\theta\theta}^{\mathrm{th}}\\
&=
4\frac{
1-f(\theta,\phi;\theta+\delta,\phi)
}{\delta^{2}}
-16\\
&=
2\frac{1-\cos(4\delta)-8\delta^{2}}{\delta^{2}}\\
&\approx
-\frac{64}{3}\delta^{2}.
\end{aligned}
\end{equation}
Here if the perturbation value $\delta = 20^\circ$, the approximation error
$\Delta^{appr}_{\theta}\approx -2.599$. {For the phase-damped state used in
Fig.~\ref{result1}(d), $\theta$ and
$\lambda$ are fixed and only the mean phase $\bar{\phi}$ is
perturbed. The corresponding SOA approximation error is}
\begin{equation}
    \begin{aligned}
         \Delta^{appr}_{\bar{\phi}} &=
\mathcal{F}^{appr}_{\bar{\phi}\bar{\phi}}-\mathcal{F}^{th}_{\bar{\phi}%
\bar{\phi}}\\
         &=\frac{2\sin^2(4\theta)(1-\cos\delta)e^{-2\lambda}}{\delta^2}-%
\sin^2(4\theta)e^{-2\lambda}\\
         &\approx-\frac{1}{12}\sin^2(4\theta)e^{-2\lambda}\delta^2
    \end{aligned}
\end{equation}
Therefore, if $\delta = 40^\circ$, and $\lambda=0.1$, the maximum approximation
error $\Delta^{appr}_{\bar{\phi}}\approx -0.033$, which is too small to be
observed in the experiment results.

\subsection{Experimental error}
In the main text, we compare the QFI matrix results measured by SOA and PSRs. It
is obvious that SOA is more fragile than PSRs when the experimental setup
technical error is considered. Here we consider the qubit state with
$|\psi(\theta,\phi)\rangle = \begin{pmatrix}
\cos(2\theta) \\
\text{e}^{i\phi}\sin(2\theta) \\
\end{pmatrix}$ by disturbing the parameter $\theta$ by $\delta$. In the real
experiment setup, many imperfections of the system will influence the
measurement results, such as the decoherence, imperfect interference, imperfect
coupling, and imprecise control of the parameters, etc. Here we only consider
the scenario where we cannot precisely control the parameter. The disturbed term
in practice should be $\delta_{exp} = \delta + \delta_{err}(\theta)$, where the
subscripts exp and err stand for the experiment and error. Therefore, the
experimental estimated QFI about $\theta$ should be modified as
\begin{equation}
 \mathcal{F}^{exp}_{\theta\theta}= 4\frac{1-\left|\langle
\psi(\theta,\phi)|\psi(\theta+\delta_{exp},\phi)\rangle \right|^2}{\delta ^2}.
\label{B1}
\end{equation}
Eq.~\eqref{B1} contains the intrinsically approximated error and the
experimental technical error of SOA. Theoretically, it can be calculated that
$\mathcal{F}^{th}_{\theta\theta} = 16$. The whole error of the SOA about
$\theta$ should be
\begin{equation}
\begin{aligned}
    \Delta_\theta &= \mathcal{F}^{exp}_{\theta\theta}-\mathcal{F}^{th}%
_{\theta\theta}= 4\frac{1-\left|\langle
\psi(\theta,\phi)|\psi(\theta+\delta_{exp},\phi)\rangle \right|^2}{\delta
^2}-16\\
    &=2\frac{1-\cos(4\delta_{exp})-8\delta^2}{\delta^2}.
\end{aligned}
\label{error}
\end{equation}
We expand $\cos(4\delta_{exp})$ to fourth-order because we choose $\delta$
equals $10^\circ$ and $20^\circ$ in the experiment, and
$\frac{\delta_{err}^2(\theta)}{\delta^2}\ll 1$.
\begin{equation}
\begin{aligned}
    \Delta_\theta &= 2\frac{1-8\delta^2-\left(1-\frac{(4\delta_{exp})^2}{2!}+%
\frac{(4\delta_{exp})^4}{4!}-O((4\delta_{exp})^6)\right)}{\delta^2}\\
    &\approx 32\frac{\delta_{err}(\theta)}{\delta}-\frac{256}{3}%
\delta\delta_{err}(\theta)-\frac{64}{3}\delta^2,
\end{aligned}
\label{expanded}
\end{equation}
where the first two terms represent the technical error $\Delta^{tech}_\theta$
of the system, and the last term is the approximated error
$\Delta^{appr}_\theta$ that stems from the SOA.

In the experiment, the calibration of the HWP and the rotation of the HWP by the
electrical motor are not precise. Therefore, if the $|\delta_{err}| =
1^{\circ}$, $\Delta^{tech}_\theta \approx\pm 2.94 $ for $\delta = 10^\circ$,
which influences the outcomes dramatically. From the result shown in the main
text, the measured $\mathcal{F}_{\theta\theta}$ with $\delta = 20^\circ$ is more
stable than $\delta = 10^\circ$, which is in alignment with
Eq.~\eqref{expanded}. If our setup is influenced mostly by the wave plates'
imperfection, we model and fit the $\delta_{err}(\theta)$ by the two sets of
measured $\mathcal{F}_{\theta\theta}$ in the experiment. We find that
\begin{equation}
    \delta_{err}(\theta) = -0.0066 +
0.0078\cos(3.95\theta)+0.011\sin(3.95\theta).
\end{equation}
We plot the modified theory lines based on the setup error of
$\mathcal{F}^{exp}_{\theta\theta}$, as shown in Fig.~\ref{Error}. In other
words, the SOA protocol can amplify the technical error in our case, while the
PSRs are more robust against the technical error.

\end{document}